# A conservative scheme for the Nernst-Planck-Poisson equations with discontinuous coefficients for describing terminal processes in excitable cells

**Zakharov A.V.**[1,2]

[1] *Kazan federal university, Kazan, Russia*
[2] *Kazan state medical university, Kazan, Russia*

***Abstract*.** In this work a numerical electrodiffusion model of the cell membrane has been created. The model is used to study the dynamics of the spatial distribution of four ions in the intracellular and extracellular environment (potassium, organic anions, sodium, and chlorine) and corresponding electrical potential. The main attention is paid to the conservativeness of the numerical scheme required for the correct description of the transition between physiological and pathological equilibria in limited extracellular space conditions which remain poorly investigated both experimentally and theoretically. The created model provides high efficiency and accuracy due to the compactness of the numerical scheme and the choice of the optimal method of coupling flows at the interfaces (cytoplasm/membrane, membrane/extracellular medium) and at the outer boundaries of the simulated space. The conservation of matter in the system is achieved through the implementation of a balance-based approach for the Nernst–Planck–Poisson equations with discontinuous coefficients. The model allows calculating not only equilibrium potentials but also detailed dynamics of ion concentrations and potentials during short-term changes in membrane permeability for different ions. A distinctive feature of the created model is the ability to describe terminal processes like irreversible changes in membrane permeability which leads to significant alteration in ion concentrations both in the cytoplasm and in the extracellular space. The ability to model irreversible and long-lasting processes is a valuable addition to models of this kind. Thus, the proposed approach can be used as a tool for understanding experimental data obtained in the study of spreading depolarizations and negative ultraslow potentials observed during migraines, head injuries and ischemic processes in the brain.

## INTRODUCTION

Studying the dynamics of the ionic composition of biological media and the magnitude of the corresponding electrical potential is an important part of fundamental and applied research on excitable cells and tissues. Various experimental and modeling approaches are used for such purposes, each of which has its own advantages and limitations.

There are quite sophisticated methods based on fluorescent probes and bioluminescent processes that allow for the measurement of ion concentrations in excitable cells with good temporal and spatial resolution [1–4]. However, the fundamental limitation of such approaches lies, first, in the assumptions about the dye distribution in the studied space and, second, in the frequently required averaging the signal over a significant area of the image [5–7]. These and other factors limit the resolving capacity of such methods, preventing the study of rapid changes in ion distributions at the subcellular level. On the other hand, measurements of ion concentrations in the cytoplasm and extracellular space over extended time periods face the problem of degradation of either the fluorescent probes or the object under study itself [8–10].

Contemporary electrophysiological techniques make it possible to measure electrical potentials in biological objects with very high temporal resolution (down to microseconds). However, these measurements are subject to significant spatial limitations due to the size of the electrode systems. The typical dimensions of the recording parts of the electrodes (from tens to hundreds of micrometers) are comparable to the sizes of the cells themselves which greatly limits the possibilities for studying the spatial profile of the electrical potential of an excitable cells system [11, 12].

Despite the efficiency of electrophysiological and photometric methods the completeness of the picture of ions electrodiffusive transport between the extracellular and intracellular spaces remains incomplete due to the difficulties of applying these approaches on a single object at the same time. Therefore, an inevitable stage in the interpretation of experimental data is theoretical reconstructions in the form of analytical and computational models.

Classical models of excitable cells describe the steady-state potential difference between remote points in media separated by a semipermeable membrane, assuming specific concentration gradients for individual ions (for example the Nernst, Donnan, and Goldman–Hodgkin–Katz equations). Other models describe the dynamics of the potential difference under conditions of variable membrane permeability (Hodgkin–Huxley equations). The basic models describing the spatial distribution of concentrations and electric potentials in the vicinity of a phase boundary (Poisson–Boltzmann or Gouy–Chapman equations, etc.) have a limited range of application due to the simplifications on which they are based.

There are many special models based on fundamental equations that allow describing various aspects of the transport of charged particles in composite or homogeneous media. Most of corresponding works are aimed at describing steady states which do not provide a complete picture. Moreover the modeling of dynamic processes is often associated with special assumptions regarding boundary conditions or the values of concentrations and potentials in the bulk phase [13–17]. But the task of a detailed study of the concentrations and electric potentials dynamics requires rejection a number of traditional simplifications (average concentration, constant flow, constant electric field, reversal potential for an ion and so on). Some tasks require calculating the exact distributions of ions and self-consistent potentials throughout the entire space of a multilayer system (cytoplasm/membrane/extracellular space) including interfacial layers. In particular, such problem arises when analyzing processes in conditions of limited intercellular space when extracellular concentrations cannot be considered constant and boundary conditions cannot be assumed to be homogeneous or to follow simple functional dependencies [18, 19].

A fundamental description of the dynamics of the spatial distribution of charged particle concentrations and the electric field they generate is provided by solving the system of Nernst–Planck–Poisson (NPP) equations which allow one to take into account the various diffusion and electrical properties of media and the interaction of charged particles [4, 20–22]. Many works are devoted to methods for solving the NPP equations in order to study both biological and technical systems under various conditions. [21, 23–29]. In this case, concentrations and/or ion fluxes fixed at the boundaries are most often considered and the medium is assumed to be homogeneous or its parameters (diffusion coefficients, dielectric permittivity) change monotonically. If layered systems with parameters that change abruptly at the interfaces between media are considered [18, 19, 30, 31], then various methods for solving the corresponding equations are applied. For example, special laws for the flows of matter across the interfaces are introduced which simplify the search for an analytical or sufficiently accurate numerical solution. [13, 31–35]. However, such techniques do not provide a general solution for describing self-consistent changes in ion fluxes and electrical potentials in biological systems. It is also possible to select special functional dependencies of the medium parameters on spatial coordinates that will ensure sharp but continuous changes, approximately describing the jump at the boundaries of the media. This approach leads to a high density of grid nodes during discretization or makes it necessary to use of non-uniform grids. In the first case, the intensity of computing resource usage increases. In the second case, the solution accuracy decreases, or the need arises to introduce corrections, which also increases the volume of computations. In such cases, calculation errors can, in particular, lead to an erroneous solution (false convergence). [36].

If it is only possible to accept the violation of the law of matter conservation when describing the dynamics of short-term processes in excitable cells [30, 37, 38], then preferred method is the direct mathematical accounting for the discontinuity of parameters, based on the corresponding continuity equations [36]. This approach not only eliminates the need for an approximate description of the spatial dependence of the multilayer systems parameters but also provides additional advantages in the form of compactness and speed of the computational scheme.

Thus, the theoretical description of the dynamics of the spatial distribution of ions and electric potentials remains only a partially solved problem. There is a certain gap in the analysis of the dynamics of the distribution of ion concentrations and the self-consistent electric potential in multilayer systems under conditions of irreversible and long-periodic changes in parameters. Such systems include, for example, groups of excitable cells whose membranes can change their permeability to various ions for extended periods. The existing experimental data obtained on such systems await appropriate analysis. [39–43].

It is worth noting separately the limitations of traditional models in terms of describing the dynamics of the concentration of ions near the membrane under conditions of rapid fluctuations in membrane potential (action potentials). The basic models do not actually extend to the near-membrane layers despite the fact that the issue has been raised long time ago [44, 45]. Meanwhile detailed models are forced to choose approximate laws governing the variation of parameters near the membrane and to use resource-intensive computational schemes or to ignore the non-conservativeness of the numerical scheme. Given that an incomplete consideration of the specific features of the distribution of ions near the membrane leads to an inadequate understanding of the processes of initial activation of voltage- and ligand-dependent sensors located on the cell membrane and in its vicinity [1, 46] further development of models of excitable cells and tissues is necessary.

This paper proposes an improvement to the electrodiffusion model of an excitable cell membrane in the form of a specific method for numerically solving the system of NPP equations which has the property of conservatism. The method under consideration makes it possible to calculate the dynamics of ion concentrations and electrical potentials for a wide range of conditions: equilibrium potentials, rapidly changing, long-periodic and irreversible changes under conditions of a limited external volume and other. For this purpose a compact numerical scheme is constructed under the assumption that the system parameters (diffusion coefficients, dielectric permittivities) have discontinuities at the phase boundaries of the multilayer medium.

## METHODS

### Problem formulation and numerical scheme

The main technical task is to numerically solve the system of Nernst–Planck–Poisson equations for a one-dimensional space divided into three parts (domains) corresponding to the intracellular medium, the membrane, and the extracellular space. (fig. 1). In a rectangular coordinate system, the equations take the form

$$\frac{\partial c_i}{\partial t} = D_i^d \left( \frac{\partial^2 c_i}{\partial x^2} + \frac{z_i F}{RT} \frac{\partial (c_i \, \partial \varphi / \partial x)}{\partial x} \right) \tag{1}$$

$$\frac{\partial^2 \varphi}{\partial x^2} = \frac{-F}{\varepsilon_d \varepsilon 0} \sum_{i=1}^{k} z_i c_i \tag{2}$$

where $c_i$ is the concentration of *i*-th ion species, $z_i$ is corresponding charge number, $D_i^d$ is the diffusion coefficient of an ion of type *i* in one of the spatial domains (*d*), φ is the electric potential, $\varepsilon_d$ is the dielectric permittivity of the medium in the domain *d*, $\varepsilon 0$ is the dielectric constant of a vacuum, *k* is the number of ions species, *F* is Faraday constant, *R* is gas constant, *T* is the absolute temperature (assumed to be 300 K).

To solve equations (1–2) using a numerical method we divide the spatial interval into *N* elements with a constant step size *dx*. In this case the coordinates of the grid nodes will correspond to the distance from the center of the simulated cell. We will look for a solution to the system of equations in terms of $\partial \varphi / \partial x$ by introducing variable $E = \partial \varphi / \partial x$. Using a fully implicit scheme we obtain the following discrete form for the internal nodes:

$$\frac{c_{i,p}^{n+1} - c_{i,p}^{n}}{dt} \frac{1}{D_{i,p}} = \frac{c_{i,p+1}^{n+1} - 2c_{i,p}^{n+1} + c_{i,p-1}^{n+1}}{dx^2} + \frac{z_i F}{RT} \frac{(c_{i,p+1}^{n+1} E_{p+1}^{n+1} - c_{i,p-1}^{n+1} E_{p-1}^{n+1})}{2dx} \tag{3}$$

$$\frac{E_{p+1}^{n+1} - E_{p-1}^{n+1}}{2dx} = \frac{-F}{\varepsilon_p \varepsilon 0} \sum_{i=1}^{k} z_i c_{i,p}^{n+1} \tag{4}$$

where $c_{i,p}^{n}$ is the concentration of *i*-th ion species at the grid node with number *p* and at the time moment with number *n*, $D_{i,p}$ is the diffusion coefficient of an ion of type *i* at the grid node with number *p*, $\varepsilon_p$ is the dielectric permittivity at the grid node with number *p*, *dt* is time discretization step. This study relies on a discontinuous relationship for the diffusion coefficients and dielectric permittivity (fig. 1):

$$D_{i,p} = \begin{cases} D_i^{Int}, & p \leq m1 \\ D_i^{M}, & m1 < p \leq m2 \\ D_i^{Ext}, & p > m2 \end{cases} \tag{5}$$

$$\varepsilon_p = \begin{cases} \varepsilon^{Int}, & p \leq m1 \\ \varepsilon^{M}, & m1 < p \leq m2 \\ \varepsilon^{Ext}, & p > m2 \end{cases} \tag{6}$$

where $D_i^{Int}$, $D_i^{M}$, $D_i^{Ext}$ are diffusion coefficients of *i*-th ion species in the intracellular, membrane and extracellular domains respectively; $\varepsilon^{Int}$, $\varepsilon^{M}$, $\varepsilon^{Ext}$ are dielectric permittivities in corresponding domains; *m1* and *m2* are indices of boundary nodes (fig. 1, *m* is the last node of the grid before the boundary, *m+1* is the first node of the neighboring domain).

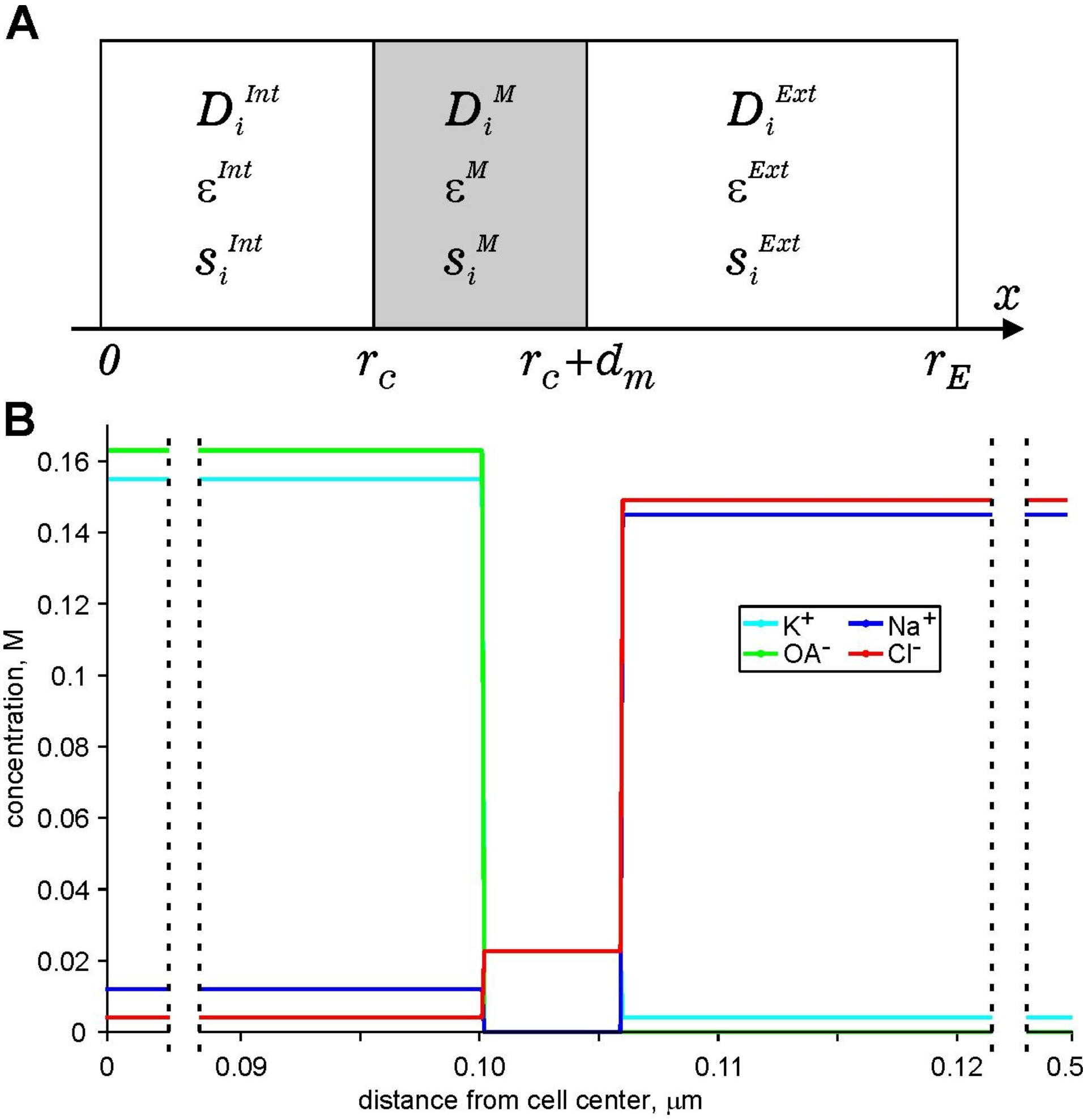

**Figure 1.** Scheme of the simulated space. A) The space is divided into three domains, each characterized by its own diffusion coefficients of ions ($D$), dielectric permittivities ($\varepsilon$) and ion solubility coefficients ($s$). The segment from $x = 0$ (cell center), to $x = r_c$ (inner surface of the membrane) corresponds to the intracellular domain (upper index *Int*). The segment $r_c < x \leq (r_c+d_m)$ is membrane domain (upper index *M*); $d_m$ is membrane thickness. The segment from $x = r_c+d_m$ (outer side of the membrane) to $x = r_E$ (outer boundary of the space) is extracellular domain (upper index *Ext*). The following sizes have been selected: $r_c$ = 100 nm, $d_m$ = 6 nm, $r_E$ = 500 nm. B) Initial distribution of potassium ($K^+$), sodium ($Na^+$), chlorine ($Cl^-$) and organic anions ($OA^-$). The exact values of the initial concentrations are provided in the table 2

## Boundary conditions

A special case of accounting for the parameters discontinuity in a multilayer medium leads to the condition of equality of substance flows at each intermediate boundary

$$D_{IN}\left(\frac{\partial c_{IN}}{\partial x}+\frac{zF}{RT}c_{IN}\frac{\partial \varphi_{IN}}{\partial x}\right)= D_{OUT}\left(\frac{\partial c_{OUT}}{\partial x}+\frac{zF}{RT}c_{OUT}\frac{\partial \varphi_{OUT}}{\partial x}\right) \tag{7}$$

where upper index *IN* corresponds to the values to the left of the boundary and *OUT* – to the right. Preliminary analysis has shown that traditional discretization schemes for equation (7) turn out to be non-conservative. Therefore we will derive the conditions for the coupling of flows at the internal (interphase) boundaries and the equations for the external boundaries from the balance equation [37]. Let us calculate the total amount of ion of type $i$ by integrating the concentration over the entire volume:

$$V_i^n = \left(c_{i,1}^n + c_{i,N}^n\right)\frac{dx}{2}+\sum_{p=2}^{N-1}c_{i,p}^n dx \tag{8}$$

where $V_i^n$ is the total count of particles of the *i*-th type at time *n*. Next, we write the time derivative of both sides of equation (8), replacing the time derivative of the concentration on the right-hand side with the right-hand side of equation (3):

$$
\begin{aligned}
\frac{V_i^{n+1} - V_i^n}{dt} = \sum_{i=2}^{N-1} D_{i,p} \left[ \frac{c_{i,p+1}^{n+1} - 2c_{i,p}^{n+1} + c_{i,p-1}^{n+1}}{dx} + \frac{z_i F}{RT} \frac{(c_{i,p+1}^{n+1} E_{p+1}^{n+1} - c_{i,p-1}^{n+1} E_{p-1}^{n+1})}{2} \right] \\
+ (\frac{c_{i,1}^{n+1} - c_{i,1}^n}{dt} + \frac{c_{i,N}^{n+1} - c_{i,N}^n}{dt}) \frac{dx}{2}
\end{aligned}
\tag{9}
$$

Using the telescopic effect [37] we obtain only the terms corresponding to the boundary nodes in the remainder. The law of matter conservation is ensured by setting the left-hand side of equation (9) to zero. Assuming the sums of the terms related to each internal and external boundary of the system are independently equal to zero, we arrive at a series of boundary equations. For the boundary between the intracellular environment and the membrane (when $p = m1+1$), we obtain

$$
\begin{gathered}
\left( c_{i,p}^{n+1} - c_{i,p}^n \right) \frac{dx}{dt} + \left( c_{i,p-1}^{n+1} - c_{i,p-1}^n \right) \frac{dx}{dt} = \\
-D_i^{Int} \left( \frac{c_{i,p-1}^{n+1} - c_{i,p-2}^{n-1}}{dx} + \frac{z_i F}{RT} \left( c_{i,p-1}^{n+1} E_{p-1}^{n+1} + c_{i,p-2}^{n+1} E_{p-2}^{n+1} \right) \right) \\
-D_i^{M} \left( \frac{c_{i,p}^{n+1} - c_{i,p+1}^{n-1}}{dx} - \frac{z_i F}{RT} (c_{i,p}^{n+1} E_p^{n+1} + c_{i,p+1}^{n+1} E_{p+1}^{n+1}) \right)
\end{gathered}
\tag{10.1}
$$

Similarly for the boundary between the membrane and the extracellular environment (with $p = m2+1$), we obtain

$$
\begin{gathered}
\left( c_{i,p}^{n+1} - c_{i,p}^n \right) \frac{dx}{dt} + \left( c_{i,p-1}^{n+1} - c_{i,p-1}^n \right) \frac{dx}{dt} = \\
-D_i^{M} \left( \frac{c_{i,p-1}^{n+1} - c_{i,p-2}^{n-1}}{dx} + \frac{z_i F}{RT} \left( c_{i,p-1}^{n+1} E_{p-1}^{n+1} + c_{i,p-2}^{n+1} E_{p-2}^{n+1} \right) \right) \\
-D_i^{Ext} \left( \frac{c_{i,p}^{n+1} - c_{i,p+1}^{n-1}}{dx} - \frac{z_i F}{RT} (c_{i,p}^{n+1} E_p^{n+1} + c_{i,p+1}^{n+1} E_{p+1}^{n+1}) \right)
\end{gathered}
\tag{10.2}
$$

For the left outer boundary ($p = 1$):

$$
\left( c_{i,p}^{n+1} - c_{i,p}^n \right) \frac{dx}{2dt} = -D_i^{Int} \left( \frac{c_{i,p}^{n+1} - c_{i,p+1}^{n-1}}{dx} - \frac{z_i F}{RT} (c_{i,p}^{n+1} E_p^{n+1} + c_{i,p+1}^{n+1} E_{p+1}^{n+1}) \right) \tag{11}
$$

For the right external boundary ($p = N$):

$$
\left( c_{i,p}^{n+1} - c_{i,p}^n \right) \frac{dx}{2dt} = -D_i^{Ext} \left( \frac{c_{i,p}^{n+1} - c_{i,p-1}^{n-1}}{dx} + \frac{z_i F}{RT} \left( c_{i,p}^{n+1} E_p^{n+1} + c_{i,p-1}^{n+1} E_{p-1}^{n+1} \right) \right) \tag{12}
$$

Equations (11) and (12) in this case serve as a replacement for the traditional Neumann condition for the external boundaries.

In this work the equality of concentrations at adjacent grid nodes on the internal boundaries (the continuity condition) is assumed. [47]

$$s_i^{Int} c_{i,m1}^{n+1} = s_i^{M} c_{i,m1+1}^{n+1} \tag{13.1}$$

$$s_i^{M} c_{i,m2}^{n+1} = s_i^{Ext} c_{i,m2+1}^{n+1} \tag{13.2}$$

где $s_i^{Int}$, $s_i^{M}$, $s_i^{Ext}$ are the solubility coefficients of ion species $i$ in the intracellular, membrane, and extracellular domains respectively.

The boundary condition for the gradient of the electric potential at the left ($p = 1$) and right ($p = N$) external boundaries is chosen in the form of an electrical insulation condition [48]

$$E_p^{n+1} = 0 \tag{14}$$

On the internal boundaries, we assume, on the one hand, Poisson’s equation holds (for $p = m1$ and $p = m2$):

$$\frac{E_p^{n+1} - E_{p-1}^{n+1}}{dx} = \frac{-F}{\varepsilon_p \varepsilon 0} \sum_{i=1}^{k} z_i c_{i,p}^{n+1} \tag{15}$$

on the other hand, there is a field jump at the boundary between media with zero surface charge. [49]

$$\varepsilon^{Int} E_{p-1}^{n+1} = \varepsilon^{M} E_p^{n+1}, p = m1 + 1 \tag{16.1}$$

$$\varepsilon^{M} E_{p-1}^{n+1} = \varepsilon^{Ext} E_p^{n+1}, p = m2 + 1 \tag{16.2}$$

When solving a system of algebraic equations that arise as a result of discretization, a linearization of the following form is used

$$c_{i,p}^{n+1} E_p^{n+1} = \frac{c_{i,p}^{n+1} E_p^{n} + c_{i,p}^{n} E_p^{n+1}}{2} \tag{17}$$

including the averaging of linear terms

$$\frac{c_{i,p}^{n+1} - 2c_{i,p}^{n+1} + c_{i,p}^{n+1}}{dx^2} = \frac{c_{i,p}^{n+1} - 2c_{i,p}^{n+1} + c_{i,p}^{n+1} + c_{i,p}^{n} - 2c_{i,p}^{n} + c_{i,p}^{n}}{2dx^2} \tag{18}$$

$$\frac{E_{p+1}^{n+1} - E_{p-1}^{n+1}}{2dx} = \frac{E_{p+1}^{n+1} - E_{p-1}^{n+1} + E_{p+1}^{n} - E_{p-1}^{n}}{4dx} \tag{19}$$

This method ensures the time symmetry of the scheme [48].

## Parameters of the simulated environment

The values of the main parameters of the simulated environment are shown in Table 1. It is important to note that this study assumed the presence of intracellular organic anions ($OA^{-}$) for which the cell membrane is impermeable. The diffusion coefficients of ions in the cell membrane should be considered as an assessment of their mobility when averaged across the entire membrane. The two values of the sodium diffusion coefficient in the membrane domain correspond to different states of the simulated system studied here.

**Table 1.** Main parameters value

| parameter \ domain | intra-cellular | membrane | extra-cellular |
| --- | --- | --- | --- |
| diffusion coefficient of potassium ($D_K$, $\times 10^9 m^2/s$) | 1.7 | 1.0 | 1.7 |
| diffusion coefficient of organic anions ($D_{OA}$, $\times 10^9 m^2/s$) | 0.1 | 0 | 0 |
| diffusion coefficient of sodium ($D_{Na}$, $\times 10^9 m^2/s$) | 1.2 | 0 / 0.05 | 1.2 |
| diffusion coefficient of chlorine ($D_{Cl}$, $\times 10^9 m^2/s$) | 1.7 | 1.0 | 1.7 |
| solubility coefficient of potassium ($s_K$, $\times 10^9 m^2/s$) | 1 | 1 | 1 |
| solubility coefficient of organic anions ($s_{OA}$, $\times 10^9 m^2/s$) | 1 | 1 | 1 |
| solubility coefficient of sodium ($s_{Na}$, $\times 10^9 m^2/s$) | 1 | 1 | 1 |
| solubility coefficient of chlorine ($s_{Cl}$, $\times 10^9 n^2/s$) | 1 | 1 | 1 |
| dielectric permittivity ($\varepsilon$) | 80 | 2.5 | 80 |

The initial values of ion concentrations in the media are shown in Table 2. The values were selected in accordance with the generally accepted understanding of the composition of extracellular and intracellular media. [35, 50]. The difference is in the chosen method for achieving the overall electroneutrality of the system. Most often the compensating intracellular anion is chlorine. In our case, the required amount of negative charge is provided by organic anions. The concentrations of potassium and chlorine in the membrane domain are arbitrarily chosen at the level expected with respect to preliminary estimates of the equilibrium value (22.66 мМ).

**Table 2.** Initial distribution of ion concentrations

| parameter \ domain | intra-cellular | membrane | extra-cellular |
| --- | --- | --- | --- |
| potassium concentration ($[K^+]$, mM) | 155 | 22.66 | 4 |
| organic anions concentration ($[OA^-]$, mM) | 163 | 0 | 0 |
| sodium concentration ($[Na^+]$, mM) | 12 | 0 | 145 |
| chlorine concentration ($[Cl^-]$, mM) | 4 | 22.66 | 149 |

## Error assessment

The measure of the numerical scheme accuracy is the relative deviation of the total amount of each ion, calculated using the formula (8):

$$er_i^n = \frac{V_i^n - V0_i}{V0_i} 100\% \tag{20}$$

where $er_i^n$ is the error in the total count of ions of type $i$ at time $n$, $V0_i$ is the initial count of ion of type $i$.

All calculations have been performed with $dx$ = 0.1 nm. The initial time discretization step ($dt$) was 0.01 ns. $dt$ was increased to 0.2 ns for periods of slow changes in the values. The system of linear algebraic equations was solved in MATLAB (MathWorks).

# RESULTS AND DISCUSSION

## Rest state equilibrium

At the first stage the ability of the constructed model to reproduce the concentration and electrical potential distributions inherent in the state resting state of an excitable cell was tested. In accordance with this non-zero membrane permeabilities for potassium and chloride were selected while the permeability for sodium was set to zero (Table 1). The model does not include active transport by Na-K-exchangers so the total sodium current under these conditions is zero. In steady state the average ion concentrations in the extracellular and intracellular environments differ slightly from the initial values which is explained by the chosen conditions of closed volume and the slight redistribution of ions at the boundaries between domains (Fig. 2A,B). The value of the transmembrane potential difference stabilized at -107 mV. (Fig. 2C). The obtained results are consistent with the concepts regarding the distribution of ions and the electric potential near a semipermeable cell membrane [51–53]. In particular, the transmembrane potential is close to the resting potential level for neurons and muscle cells. Furthermore, the relationship between the ion concentration in the near-membrane region and the magnitude of the electric potential can be approximated by the Boltzmann equation and the exponential dependence of the electric potential on the distance from the interface between the media is consistent with the Poisson–Boltzmann equation (in the Debye approximation), with corrections for the non-binary nature of the electrolyte and the limitation of the system volume.

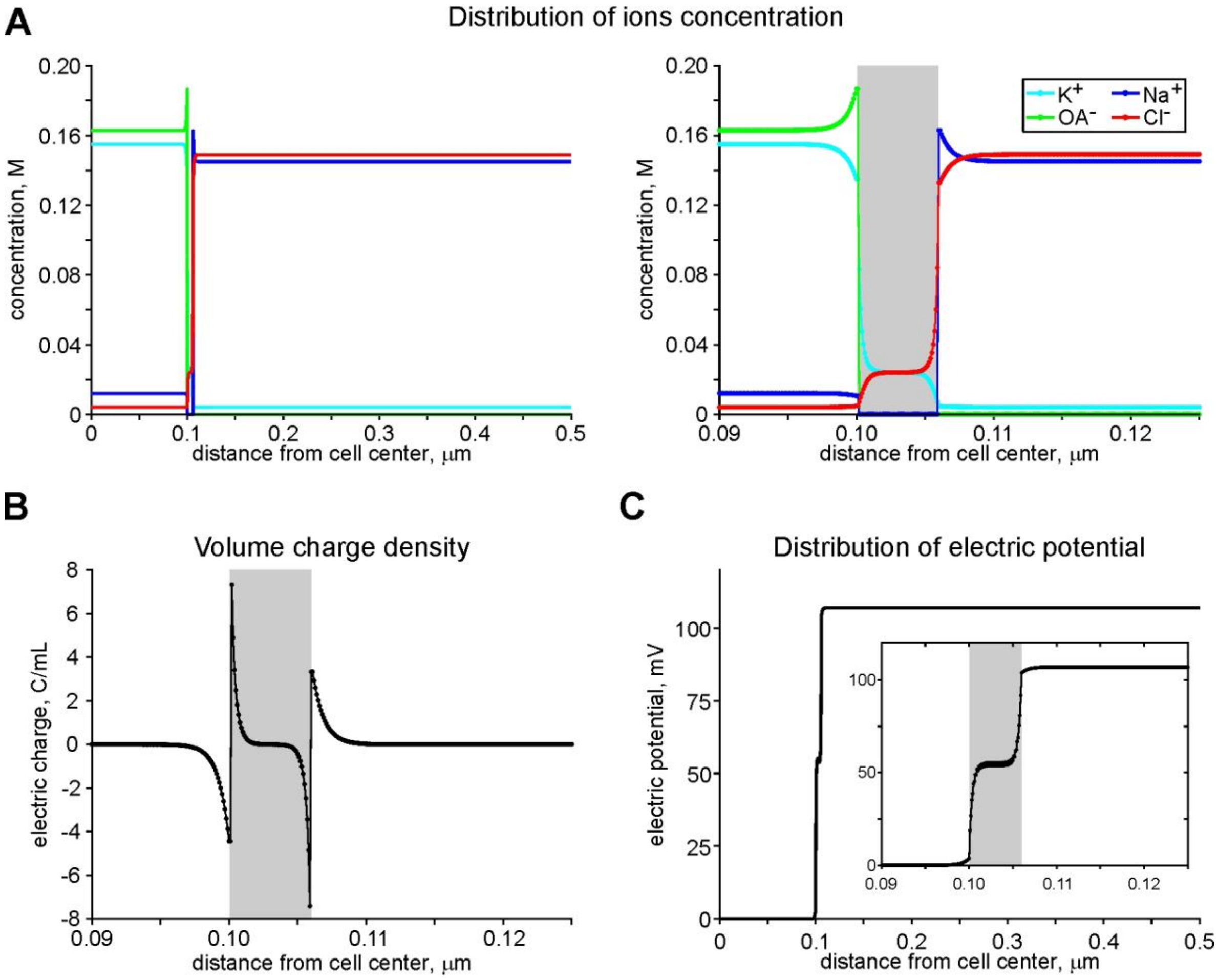

**Figure 2.** Equilibrium distribution of ions and electric potential at zero membrane permeability to sodium. A) Distribution of concentrations and potential 1.1871 ms after the start of the model time. On the right, an enlarged section near the membrane is shown, with the characteristic separation of oppositely charged ions at the boundaries between domains. The membrane domain is indicated by a gray rectangle.

B) Distribution of bulk charge in the near-membrane region. The charge density approaches zero at a distance from the medium boundary. C) Distribution of electric potential. The inset shows an enlarged section near the membrane, where the main potential difference spike occurs

## Equilibrium in the state of depolarization block

Next, the dynamics of the distributions were studied under conditions of non-zero membrane permeability to sodium which instantly increases to a level of 0.05. This part of the numerical experiment reproduces irreversible depolarization of an excitable cell during which there is no subsequent reduction in membrane permeability to sodium and no restoration of ion gradients via active transport. Such behavior (depolarization block) is characteristic, for example, of neurons under conditions of spreading depolarizations [54–57]. The calculations reveal a complex dynamics of ion concentrations and potentials at interfaces in the first tens of microseconds after an instantaneous increase in membrane permeability to sodium ions (Fig. 3). In particular, the spatial distribution of sodium is characterized by significant unevenness for up to 30 μs (Fig. 3A). During this period, the ion concentration near the membrane is several times higher than in the rest of the cell volume. Such a numerical experiment makes it possible to estimate the effective concentration of key signaling ions when analyzing the mechanisms of cellular signaling involving membrane sensors.

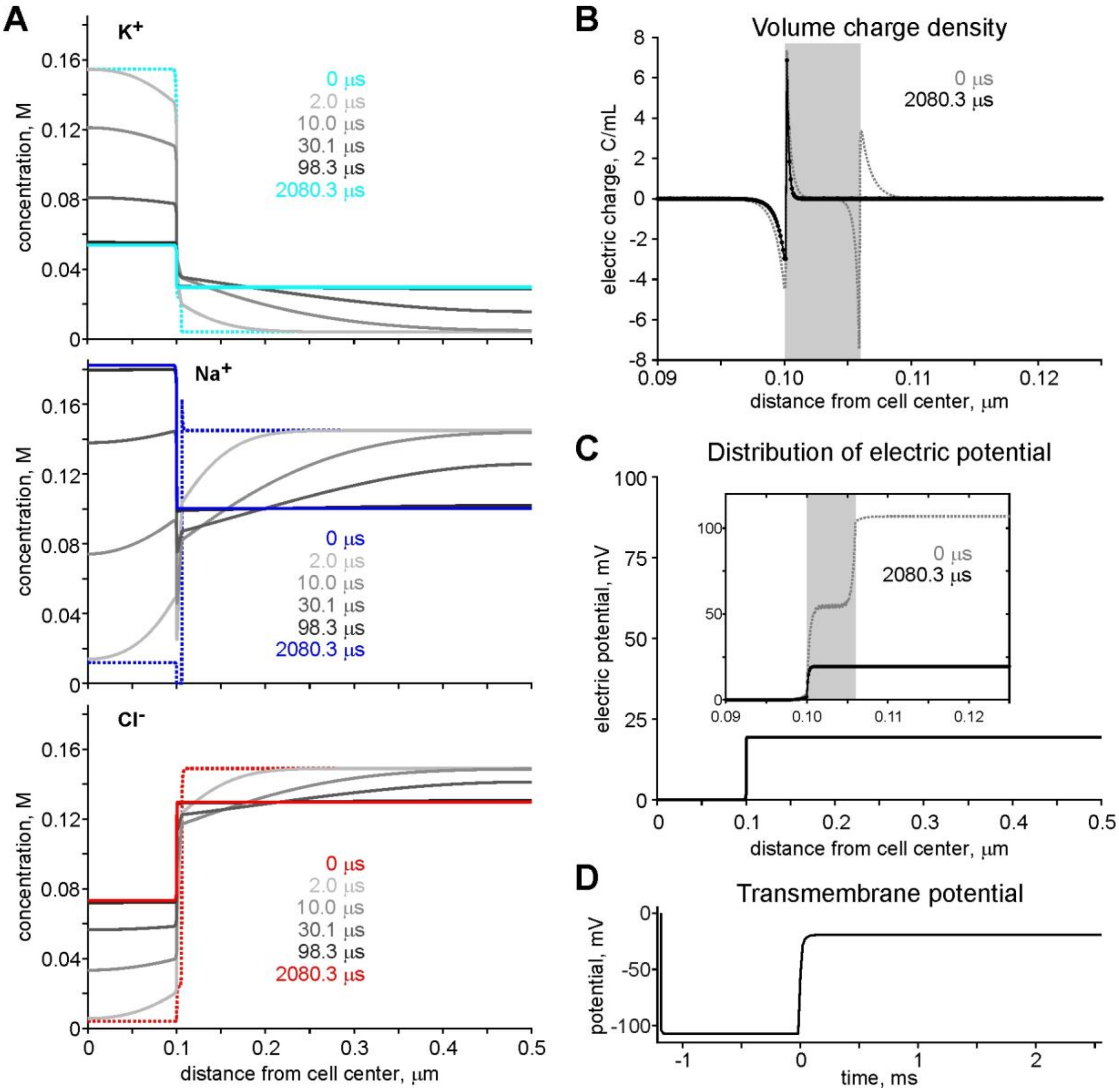

**Figure 3.** The evolution of ion distributions and electrical potential during an irreversible change in membrane permeability to sodium. A) Distribution of potassium, sodium, and chlorine concentrations, respectively, after 2, 10, 30.1, 98.3, and 2080.3 μs following an increase in membrane permeability to sodium. The new equilibrium state is practically reached 0.25 ms after the start of sodium ion diffusion. B) Comparison of equilibrium charge distributions before (0 ms) and after (2.0803 ms) an increase in membrane permeability to sodium. C) The new electric potential distribution. The inset shows the near-membrane region. D) Changes in the transmembrane potential difference during transitions between equilibrium states. Zero on the time scale corresponds to the moment when membrane permeability to sodium increases

## Conservativeness of the numerical scheme

The main goal of this work is to find an appropriate numerical scheme that ensures compliance with the law of mass conservation when solving the system of NPP equations with discontinuous parameters. Figure 4 shows the relative computational error estimated using formula (20) and its first derivative. The dependence of the total charge of the system on time and the rate of its change are also shown. The graphs presented indicate that the errors are limited both for individual ions and for the total charge of the system. In other words, over time, the error stops changing and remains within limits that become narrower the smaller the chosen sampling step.

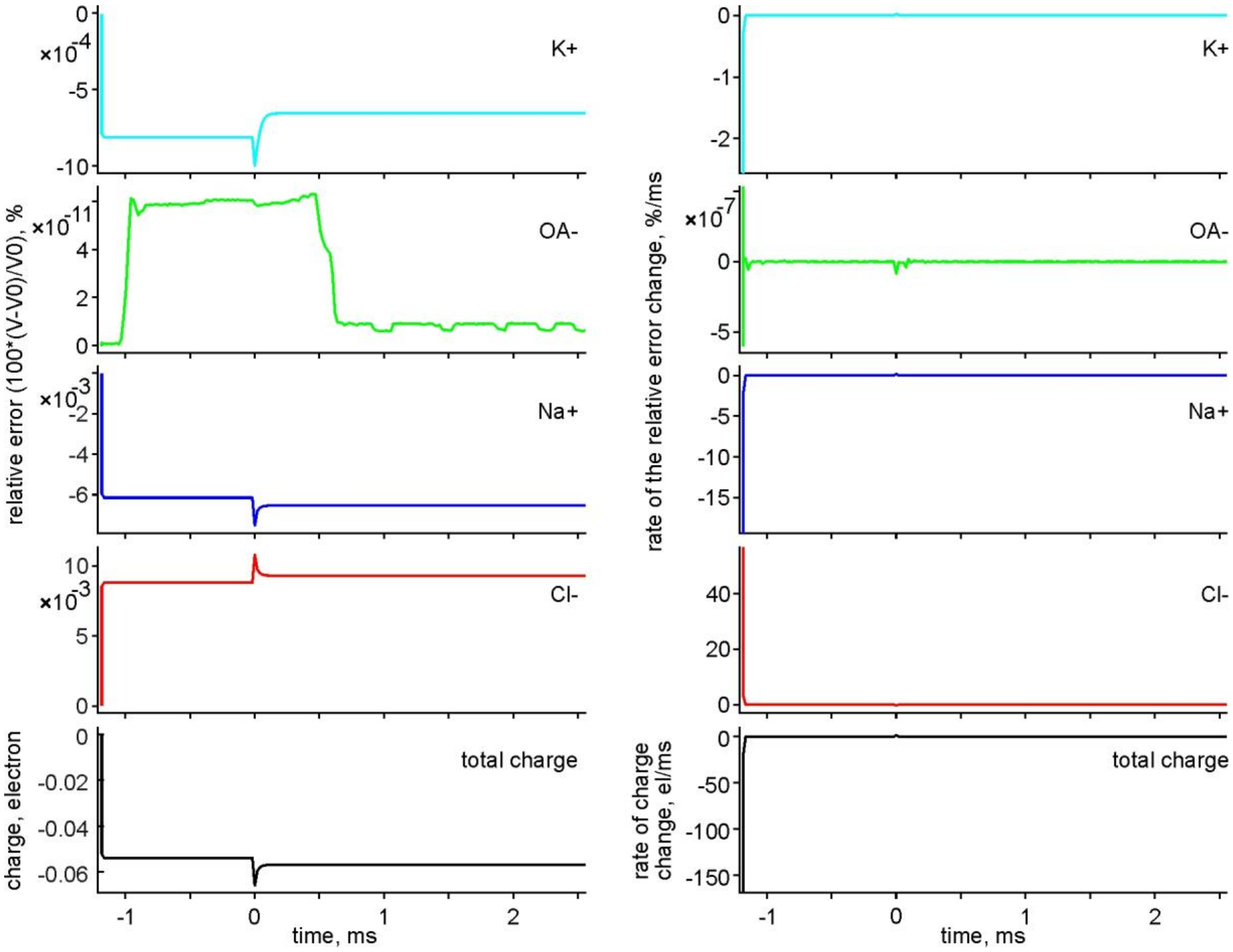

**Figure 4.** Limitation of computational error. On the left, the relative errors (estimated using formula (20)) and the total charge of the system are shown. Zero on the time scale corresponds to the moment when the membrane permeability to sodium increases. The relative error remains limited and the total charge of the initially electroneutral system does not exceed the charge of one electron throughout the entire simulation time. On the right, graphs of the rates of change of the relative errors and the total charge of the system are presented. The tendency of the rates to approach zero upon reaching equilibrium states also indicates the limitation of computational errors

# CONCLUSIONS

The developed computational scheme for solving the system of NPP equations exhibits stability and convergence properties, ensuring compliance with the law of mass conservation. The balance method used for equations with discontinuous coefficients makes it possible to avoid densifying the spatial grid nodes and maintain a high computational speed. Although the selected model parameters do not fully correspond to real systems, they make it possible to verify the fundamental operability of the computational scheme and its suitability for describing electrodiffusion in a system with internal boundaries.

The developed model of the excitable cell membrane also allows for a detailed study of the effects of the mobility of organic anions which are usually assumed to be fixed and evenly distributed throughout the cell volume. Classical literature contains references to the presence of fixed charges in the intracellular environment [8, 51], but in most model studies chlorine takes their place [35, 50, 58]. Given the possible role of organic anions in long-term processes [10, 37], it is preferable to build models that include not only their presence but also their possible mobility.

The model developed in this study, on the one hand, takes into account the details of the dynamics of concentrations and electrical potentials in the perimembrane region that is the key zone for the transduction of signals in intercellular communication. [1, 46]. On the other hand, it adequately describes the influence of the limited space of the extracellular environment which can be a significant addition to multiscale models of slow processes such as spreading depolarizations [21, 59–61]. The combination of these degrees of freedom in the model opens up new possibilities for studying the processes of generating pathological electrophysiological signals observed during epilepsy, migraine, ischemia, and other disorders of the central nervous system.

This work was supported by Russian Science Foundation, grant № 22-15-00236-П, https://rscf.ru/project/22-15-00236/.

## REFERENCES

1. Antonov S.M., Sibarov D.A. Evaluation and experimental monitoring of calcium in plasma membrane inner nanoscale cytoplasm regions. *Commun Biol*. 2025. V. 8. No. 1. P. 1829. doi: 10.1038/s42003-025-09381-1
2. Ponomareva D., Petukhova E., Bregestovski P.. Simultaneous monitoring of pH and chloride ($Cl^-$) in brain slices of transgenic mice. *Int J Mol Sci.* 2021. V. 22. No. 24. doi: 10.3390/ijms222413601
3. Mukhametshina A., Petrov A., Fedorenko S., Petrov K., Nizameev I., Mustafina A., Sinyashin O. Luminescent nanoparticles for rapid monitoring of endogenous acetylcholine release in mice atria. *Luminescence.* 2018. V. 33. No. 3. P. 588–593. doi: 10.1002/bio.3450
4. Guerrier C., Dellazizzo T.T., Galtier N., Haas K. An algorithm based on a Cable-Nernst Planck model predicting synaptic activity throughout the dendritic arbor with micron specificity. *Neuroinformatics.* 2023. V. 21. No. 1. P. 207–220. doi: 10.1007/s12021-022-09609-z
5. Simpson A.W. Fluorescent measurement of [Ca2+]c: basic practical considerations. *Methods Mol Biol.* 1999. V. 114. P. 3–30. doi: 10.1385/1-59259-250-3:3
6. Yang L., Pathiranage V., Zhou S., Sun X., Zhang H., Lai C., Gu C., Subach F.V., Drobizhev M., Walker A.R., Piatkevich K.D. Sensitive red fluorescent indicators for real-time visualization of potassium ion dynamics in vivo. *PLOS Biol.* 2025. V. 23. No. 9. P. 1–36. doi: 10.1371/journal.pbio.3002993
7. Szmacinski H., Lakowicz J.R. Potassium and sodium measurements at clinical concentrations using phase-modulation fluorometry. *Sens Actuators B Chem.* 1999. V. 60. No. 1. P. 8–18. doi: 10.1016/s0925-4005(99)00235-x
8. Elkin B.S., Shaik M.A., Morrison B. Fixed negative charge and the Donnan effect: a description of the driving forces associated with brain tissue swelling and oedema. *Philos Trans A Math Phys Eng Sci.* 2010. V. 368. No. 1912. P. 585–603. doi: 10.1098/rsta.2009.0223

9. Guizouarn H., Motais R., Garcia-Romeu F., Borgese F. Cell volume regulation: the role of taurine loss in maintaining membrane potential and cell pH. *J Physiol.* 2000. V. 523. No. 1. P. 147–54. doi: 10.1111/j.1469-7793.2000.t01-1-00147.x
10. Ling G.N. *Life: at the cell and below cell level.* Pacific Press. 2001.
11. Buzsáki G., Anastassiou C.A., Koch C. The origin of extracellular fields and currents — EEG, ECoG, LFP and spikes. *Nat Rev Neurosci.* 2012. V. 13. No. 6. P. 407–420. doi: 10.1038/nrn3241
12. Kipke D.R., Shain W., Buzsáki G., Fetz E., Henderson J.M., Hetke J.F., Schalk G. Advanced neurotechnologies for chronic neural interfaces: new horizons and clinical opportunities. *J Neurosci.* 2008 V. 28. No. 46. P. 11830–11838. doi: 10.1523/JNEUROSCI.3879-08.2008
13. Sætra M.J., Einevoll G.T., Halnes G. An electrodiffusive, ion conserving Pinsky-Rinzel model with homeostatic mechanisms. *PLOS Comput Biol.* 2020. V. 16. No. 4. P. 1–36. doi: 10.1371/journal.pcbi.1007661
14. Bulaj P.M., Molchanov P.G., Cherenkevich S.N., Afanasenkov D.S., Pitlik T.N. Neodnorodnyj perenos zaryada cherez biologicheskie membrany [Heterogeneous charge transfer across biological membranes]. *Vestnik BGU Seriya 1, Fizika Matematika Informatika.* 2008. № 1. P. 3–7. (in Russian)
15. Bulaj P.M., Molchanov P.G., Cherenkevich S.N. Mekhanizmy formirovaniya vnekletochnyh ehlektricheskih signalov pri adgezii kletok k poverhnosti [Mechanisms of formation of extracellular electrical signals during cell adhesion to a surface]. *Vestnik BGU Seriya 1, Fizika Matematika Informatika.* 2008. № 3. P. 7–10. (in Russian)
16. Zabolockij V.I., Lebedev K.A., Shel'deshov N.V., Ivanova V.V., Kasparov M.A. Matematicheskaya model' perenosa ionov cherez granicu razdela: ionoobmennaya membrana/sil'nyj ehlektrolit [Mathematical model of ion transport across the interface: ion‑exchange membrane/strong electrolyte]. *Nauchnyj zhurnal KubGAU.* 2016 № 124. P. 210–242. (in Russian)
17. Constantin P., Ignatova M., Lee F-N. Nernst–Planck–Navier–Stokes systems far from equilibrium. *Arch Ration Mech Anal.* 2021. V. 240. No. 2. P. 1147–1168. doi: 10.1007/s00205-021-01630-x
18. Jæger K.H., Ivanovic E., Kucera J.P., Tveito A. Nano-scale solution of the Poisson-Nernst-Planck (PNP) equations in a fraction of two neighboring cells reveals the magnitude of intercellular electrochemical waves. *PLOS Comput Biol.* 2023 V. 19. No. 2. P. 1–31. doi: 10.1371/journal.pcbi.1010895
19. Jæger K.H., Tveito A. Accurate computation of ionic concentrations in the synaptic cleft requires the full Poisson–Nernst–Planck (PNP) equations. *PLOS Comput Biol.* 2026. V. 22. No. P. 1–19. doi: 10.1371/journal.pcbi.1014341
20. Plyusnina T.Yu., Lobanov A.I., Lavrova A.I., Starozhilova T.K., Riznichenko G.Yu., Rubin A.B. Novye prostranstvenno-vremennye rezhimy v sisteme reakciya-ehlektrodiffuziya [New spatiotemporal regimes in the reaction‑electrodiffusion system]. *Biofizika.* 2002. V. 47. № 2. P. 277–282. (in Russian)
21. Almeida A.C.G., Texeira H.Z., Duarte M.A., Infantosi A.F.C. Modeling extracellular space electrodiffusion during Leão’s spreading depression. *IEEE Trans Biomed Eng.* 2004. V. 51. No. 3. P. 450–458. doi: 10.1109/TBME.2003.821010
22. Wang Y., Shen J., Zhang L., Zhang M. Studies on reversal potential via classical Poisson-Nernst-Planck systems. Part I: multiple pieces of nonzero permanent charges having the same sign. *Qual Theory Dyn Syst.* 2025. V. 24. No. 6. P. 261. doi: 10.1007/s12346-025-01418-4
23. Gorobchenko A.D., Gil V.V, Nikonenko V.V., Sharafan M.V. Mathematical modeling of the selective transport of singly charged ions through multilayer composite ion-exchange membrane during electrodialysis. *Membr Membr Technol.* 2022. V. 4. No. 6. P. 423–432. doi: 10.1134/S251775162206004X

24. Korzhov E.N., Chopchiyan A.S. Matematicheskoe modelirovanie ehlektrodiffuzionnogo processa perenosa okolo ionoselektivnoj membrany s uchyotom ob"yomnogo ehlektricheskogo zaryada [Mathematical modeling of the electrodiffusion process of transport near an ion-selective membrane, taking into account the bulk electric charge.]. *Sorbcionnye i hromatograficheskie processy.* 2007. V. 7. № 5. P. 815–823. (in Russian)
25. Uzdenova A.M. Modeling of ion transport in a three-layer system with an ion-exchange membrane based on the Nernst–Planck and displacement current equations. *Membr Membr Technol.* 2024. V. 6. No. 1. P. 1–8. doi: 10.1134/S2517751624010074
26. Lingenfelter P., Sokalski T., Lewenstam A. Numerical solution of the coupled Nernst-Planck and poisson equations for ion-selective membrane potentials. *MRS Online Proc Libr.* 2003. V. 752. No. 1. P. 811. doi: 10.1557/PROC-752-AA8.11
27. Mofidi H., Yang W., Zhang M. A perspective on multiscale electrodiffusion and model selection for ion transport in energy-storage nanomaterials. *Nanomaterials.* 2026. V. 16. No. 17. P. 1124. doi: 10.3390/nano16171124
28. Eberhardt F. Ion-concentration gradients induced by synaptic input increase the voltage depolarization in dendritic spines. *J Comput Neurosci.* 2024. V. 52. No. 1. P. 1–19. doi: 10.1007/s10827-024-00864-4
29. Prohl A., Schmuck M. Convergent discretizations for the Nernst–Planck–Poisson system. *Numer Math.* 2009. V. 111. No. 4. P. 591–630. doi: 10.1007/s00211-008-0194-2
30. Афанасенков Д.С., Булай П.М., Питлик Т.Н., Черенкевич С.Н. Электродиффузионная модель возбудимой клеточной мембраны [Electrodiffusion model of an excitable cell membrane]. *Vestnik BGU Seriya 1, Fizika Matematika Informatika.* 2007. № 1. P. 3–8. (in Russian)
31. Jæger H.K., Tveito A. Electrodiffusion dynamics in the cardiomyocyte dyad at nano-scale resolution using the Poisson-Nernst-Planck (PNP) equations. *PLOS Comput Biol.* 2025. V. 21. No. 6. P. 1–41. doi: 10.1371/journal.pcbi.1013149
32. Zabolockij V.I., Lebedev K.A., Shel'deshov N.V. Perenos ionov cherez membranu v usloviyah predshestvuyushchej medlennoj gomogennoj himicheskoj reakcii v diffuzionnom sloe [Ion transport through a membrane under conditions of a preceding slow homogeneous chemical reaction in the diffusion layer.]. *Ehlektrohimiya.* 2017. V 53. № 9. P. 1083–1097. (in Russian)
33. Lewis O.L., Keener J.P. Enhanced electrodiffusive transport across a mucus layer. *SIAM J Appl Math.* 2021. V. 81. No. 3. P. 965–981. doi: 10.1137/20m1348327
34. Sætra M.J., Einevoll G.T., Halnes G. An electrodiffusive neuron-extracellular-glia model for exploring the genesis of slow potentials in the brain. *PLOS Comput Biol.* 2021. V. 17. No. 7. P. 1–45. doi: 10.1371/journal.pcbi.1008143
35. Pods J., Schönke J., Bastian P. Electrodiffusion models of neurons and extracellular space using the Poisson-Nernst-Planck equations—numerical simulation of the intra- and extracellular potential for an axon model. *Biophys J.* 2013. V. 105. No. 1. P. 242–254. doi: 10.1016/j.bpj.2013.05.041
36. Samarskij. A.A. Vvedenie v teoriyu raznostnyh skhem [Introduction to the theory of difference schemes]. M.: Nauka, 1971. 552 p. (in Russian)
37. Flavell A., Machen M., Eisenberg B., Kabre J., Liu C., Li X. A conservative finite difference scheme for Poisson–Nernst–Planck equations. *J Comput Electron.* 2014. V. 13. No. 1. P. 235–249. doi: 10.1007/s10825-013-0506-3
38. Gillespie D., Nonner W., Eisenberg R.S. Coupling Poisson–Nernst–Planck and density functional theory to calculate ion flux. *J Phys Condens Matter.* 2002. V. 14. No. 46. P. 12129. doi: 10.1088/0953-8984/14/46/317
39. Leao AAP. Spreading depression of activity in the cerebral cortex. J Neurophysiol. 1944;7:359–90.

40. Bures J. The ontogenetic development of steady potential differences in the cerebral cortex in animals. *Electroencephalogr Clin Neurophysiol.* 1957. V. 9. No. 1. P. 121–130. doi: 10.1016/0013-4694(57)90116-5
41. Vinokurova D., Zakharov A., Chernova K., Burkhanova-Zakirova G., Horst V., Lemale C.L., Dreier, J.P., Khazipov R. Depth-profile of impairments in endothelin-1 – induced focal cortical ischemia. *J Cereb Blood Flow Metab.* 2022. V. 42. No. 10. P. 1944–1960. doi: 10.1177/0271678X221107422
42. Juzekaeva E., Gainutdinov A., Mukhtarov M., Khazipov R. Dynamics of the hypoxia-induced tissue edema in the rat barrel cortex in vitro. *Front Cell Neurosci.* 2018. V. 12. Article No. 502. doi: 10.3389/fncel.2018.00502
43. Lückl J., Lemale C.L., Kola V., Horst V., Khojasteh U., Oliveira-Ferreira A.I., Major S., Winkler M.K.L., Kang E-J, Schoknecht K., et al. The negative ultraslow potential, electrophysiological correlate of infarction in the human cortex. *Brain.* 2018 V. 141. No. 6. P. 1734–1752. doi: 10.1093/brain/awy102
44. Levich V. Teoriya neravnovesnogo dvojnogo sloya [Theory of non-equilibrium double layer]. *Doklady AN SSSR.* 1949. V. 67. № 2. P. 309–312. (in Russian)
45. Huang J., Tsirlina G. Nonequilibrium electrical double layer: refinement and clarification of 1949 Levich’s idea. *J Solid State Electrochem.* 2026. V. 30. No. 3. P. 967–981. doi: 10.1007/s10008-025-06461-4
46. Guerrier C., Holcman D. The first 100 nm inside the pre-synaptic terminal where calcium diffusion triggers vesicular release. *Front Synaptic Neurosci.* 2018. V. 10. Article No. 23. doi: 10.3389/fnsyn.2018.00023
47. Bekman I.N. Matematika diffuzii [The mathematics of diffusion]. M.: OntoPrint; 2016. 400 p. (in Russian)
48. Vabishchevich P.N., Iliev O.P. Chislennoe reshenie nestacionarnyh zadach dlya sistemy uravnenij Nernsta–Planka [Numerical solution of non-stationary problems for the Nernst–Planck equation system]. *Matem modelirovanie.* 2012. V. 24. № 10. P. 133–148. (in Russian)
49. Il'in V.P. Balansnye approksimacii povyshennoj tochnosti dlya uravneniya Puassona [High-precision balance approximations for Poisson’s equation]. *Sib matem zhurn.* 1996. V. 37. № 1. P. 151–169. (in Russian)
50. Halnes G., Østby I., Pettersen K.H., Omholt S.W., Einevoll G.T. Electrodiffusive model for astrocytic and neuronal ion concentration dynamics. *PLOS Comput Biol.* 2013. V. 9. No. 12. P. 1–16. doi: 10.1371/journal.pcbi.1003386
51. Rubin A.B. Biofizika. Tom 2: Biofizika kletochnyh processov [Biophysics. Volume 2: Biophysics of Cellular Processes.]. M.: Knizhnyj dom Universitet Moskva; 1999. 468 p. (in Russian)
52. Ermakov Y.A. Boundary potential of lipid bilayers: methods, interpretations and biological applications. *J Phys Conf Ser.* 2017. V. 794. No. 1. P. 12007. doi: 10.1088/1742-6596/794/1/012007
53. Grecova N.V., Grecov M.V., Avdeyuk O.A., Chigirinskaya N., Solov'eva O.Yu., Pavlova E.S. Matematicheskoe modelirovanie dzeta-potenciala v primembrannom sloe [Mathematical modeling of the zeta potential in the membrane boundary layer]. *Sovremennye naukoyomkie tekhnologii.* 2022. № 2. P. 39–43. (in Russian)
54. Hartings J.A., Shuttleworth C.W., Kirov S.A., Ayata C., Hinzman J.M., Foreman B., Andrew R.D., Boutelle M.G., Brennan K.C., Carlson A.P., et al. The continuum of spreading depolarizations in acute cortical lesion development: Examining Leão’s legacy. *J Cereb blood flow Metab.* 2017. V. 37. No. 5. P. 1571–1594. doi: 10.1177/0271678X16654495
55. Rader R.K., Lanthorn T.H. Experimental ischemia induces a persistent depolarization blocked by decreased calcium and NMDA antagonists. *Neurosci Lett.* 1989. V. 99. No. 1–2, P. 125–30. doi: 10.1016/0304-3940(89)90276-0

56. Nasretdinov A., Vinokurova D., Lemale C.L., Burkhanova-Zakirova G., Chernova K., Makarova J., Herreras O., Dreier J.P., Khazipov R. Diversity of cortical activity changes beyond depression during spreading depolarizations. *Nat Commun.* 2023. V. 14. No. 1. P. 7729. doi: 10.1038/s41467-023-43509-3
57. Gainutdinov A., Juzekaeva E., Mukhtarov M., Khazipov R. Anoxic spreading depolarization in the neonatal rat cortex in vitro. *Front Cell Neurosci.* 2023. Article No. 17. doi: 10.3389/fncel.2023.1106268
58. Ellingsrud A.J., Solbrå A., Einevoll G.T., Halnes G., Rognes M.E.. Finite element simulation of ionic electrodiffusion in cellular geometries. *Front Neuroinform.* 2020. V. 14. Article No. 11. doi: 10.3389/fninf.2020.00011
59. Tuttle A., Riera D.J., Mori Y. A computational study on the role of glutamate and NMDA receptors on cortical spreading depression using a multidomain electrodiffusion model. *PLOS Comput Biol.* 2019. V. 15. No. 12. P. 1–27. doi: 10.1371/journal.pcbi.1007455
60. Miura R.M., Huang H., Wylie J.J. Mathematical approaches to modeling of cortical spreading depression. *Chaos An Interdiscip J Nonlinear Sci.* 2013. V. 23. No. 4. P. 46103. doi: 10.1063/1.4821955
61. Herreras O., Makarova J. Mechanisms of the negative potential associated with Leão’s spreading depolarization: a history of brain electrogenesis. *J Cereb Blood Flow Metab.* 2020. V. 40. No. 10. P. 1934–1952. doi: 10.1177/0271678X20935998

# Консервативная схема решения системы уравнений Нернста-Планка-Пуассона с разрывными коэффициентами для описания терминальных процессов в возбудимых клетках

**Захаров А.В.**[*1,2]

[1] *Казанский федеральный университет, Казань, Россия*
[2]*Казанский государственный медицинский университет, Казань, Россия*

***Аннотация.*** В данной работе создана численная электродиффузионная модель клеточной мембраны, пригодная для описания возбудимой клетки в условиях нормы и при значительном удалении от физиологических состояний. С помощью модели исследуется динамика пространственного распределения четырёх ионов внутриклеточной и внеклеточной сред (калий, органические анионы, натрий, хлор) и создаваемого ими электрического потенциала. Основное внимание уделено консервативности численной схемы, необходимой для корректного описания перехода между физиологическими и патологическими равновесиями в условиях ограниченного межклеточного пространства, которые остаются мало изученными как экспериментально, так и теоретически. Созданная модель обеспечивает быстродействие и точность за счёт компактности численной схемы и выбора оптимального метода сопряжения потоков на границах сред (цитоплазма/мембрана, мембрана/внеклеточная среда) и на внешних границах моделируемого пространства. Корректное выполнение на уровне численной схемы закона сохранения вещества достигается за счёт частной реализации балансного метода для уравнений Нернста-Планка-Пуассона с разрывными коэффициентами. Модель позволяет вычислять не только равновесные потенциалы, но и детальную динамику концентраций ионов и потенциалов при кратковременных изменениях проницаемости мембраны для разных ионов, что является основной функцией большинства подобных моделей. Отличительной особенностью созданной модели является возможность описания терминальных процессов, характеризующихся необратимым изменением проницаемости мембраны и значительными изменениями концентраций ионов как в цитоплазме, так и во внеклеточном пространстве. Возможность моделировать необратимые и долгопериодические процессы является существенным дополнением моделей такого рода и может быть использована как инструмент осмысления экспериментальных данных, получаемых при исследовании таких явлений как распространяющиеся деполяризации и сверхмедленные отрицательные потенциалы, возникающие при эпилепсии, мигренях, травмах головы и при ишемических процессах головного мозга.

## ВВЕДЕНИЕ

Изучение динамики ионного состава биологических сред и величины соответствующего электрического потенциала является важной частью фундаментальных и прикладных исследований возбудимых клеток и тканей. Для подобных целей используют различные экспериментальные и модельные подходы, каждый из которых имеет свои преимущества и ограничения.

[*]AnVZaharov@kpfu.ru

Сегодня существуют достаточно тонкие методы на основе флуоресцентных зондов и биолюминесцентных процессов, обеспечивающие измерение концентраций ионов в возбудимых клетках с хорошим временным и пространственным разрешение [1–4]. Однако, фундаментальным ограничением таких подходов являются предположения о характере распределения красителя в исследуемом пространстве и необходимость усреднения сигнала по значительной площади изображения [5–7]. Эти и другие факторы ограничивают разрешающую способность подобных методов, не позволяя изучать быстрые изменения распределений ионов на субклеточном уровне. С другой стороны, измерения концентраций ионов в цитоплазме и внеклеточном пространстве на длительных временах сталкиваются с проблемой деградацией либо флуоресцентных зондов, либо самого исследуемого объекта [8–10].

Современная электрофизиологическая техника позволяет измерять электрические потенциалы в биологических объектах с очень высоким временным разрешением (до микросекунд). Однако эти измерения встречают значительные пространственные ограничения, обусловленные размерами электродных систем. Характерные размеры регистрирующих частей электродов (от единиц до сотен микрометров) сопоставимы с размерами самих клеток, что сильно ограничивает возможности исследования пространственного профиля электрического потенциала системы возбудимых клеток [11, 12].

Несмотря на развитость электрофизиологических и фотометрических методов, полнота картины процессов электродиффузионного переноса веществ между внеклеточным и внутриклеточным пространствами остаётся под вопросом из-за сложностей совместного применения этих подходов на одном объекте. Поэтому неизбежным этапом осмысления экспериментальных данных являются теоретические обобщения в виде аналитических и вычислительных моделей.

Классические модели возбудимых клеток описывают стационарную разность потенциалов в удалённых точках сред, разделённых полупроницаемой мембраной, в предположении определённых градиентов концентраций для отдельных ионов (уравнения Нернста, Доннана, Гольдмана-Ходжкина-Катца), или динамику разности потенциалов в условиях переменной проницаемости мембраны (уравнения Ходжкина-Хаксли). Базовые модели, описывающие пространственное распределение концентраций и потенциалов в окрестности границы раздела фаз (уравнения Пуассона-Больцмана, Гуи-Чэпмена и т.п.), имеют ограниченную область применения из-за упрощений, в рамках которых они построены.

Существует много специальных моделей, базирующихся на фундаментальных уравнениях, позволяющих описывать различные аспекты переноса заряженных частиц в составных или однородных средах. Большая часть подобных работ нацелена на описание стационарных состояний, которые не предоставляют полной картины, а моделирование динамических процессов часто сопряжено с допущениями в части граничных условий или значений концентраций и потенциалов в объёмной фазе [13–17]. Задача же детального исследования динамики концентраций и потенциалов заставляет отказаться от ряда традиционных упрощений (средняя концентрация, постоянный поток, постоянное электрическое поле, потенциал реверсии для иона и т.п.). Некоторые задачи требуют вычисления точных распределений ионов и самосогласованных потенциалов во всём пространстве многослойной системы (цитоплазма/мембрана/внеклеточная среда), включая примембранные слои. В частности такая задача возникает при анализе процессов в условиях ограниченного межклеточного пространства, когда нельзя считать внеклеточные концентрации постоянными, а граничные условия однородными или подчиняющимися простым функциональным зависимостям [18, 19].

Достаточно полное описание динамики пространственного распределения концентраций заряженных частиц и порождаемого ими электрического поля даёт решение системы уравнений Нернста-Планка-Пуассона (НПП), которые позволяют учитывать различные диффузионные и электрические свойства сред и взаимодействие заряженных частиц [4, 20–22]. Многие работы посвящены методам решения уравнений НПП с целью исследования как биологических и технических систем в различных условиях [21, 23–29]. При этом чаще всего рассматриваются фиксированные на границах концентрации и/или потоки ионов, а среда считается однородной или её параметры (коэффициенты диффузии, диэлектрической проницаемости) меняются монотонно. Если же рассматриваются многослойные системы с параметрами, которые скачком меняются на границах сред [18, 19, 30, 31], то применяются различные методы решения соответствующих уравнений. Например, вводятся специальные законы для потоков вещества через границы, что упрощают поиск аналитического или достаточно точного численного решение [13, 31–35]. Однако такие приёмы не дают общего решения для описания самосогласованных изменений потоков ионов и электрических потенциалов в биологических системах. Также можно подобрать специальные функциональные зависимости параметров среды от пространственных координат, которые обеспечат резкие, но безразрывные изменения, приближённо описывая скачок на границах сред. Такой подход приводит к высокой плотности узлов сетки при дискретизации, либо вынуждает использовать неравномерные сетки. В первом случае возрастает ресурсоёмкость вычислений, во втором – снижается точности решения, либо возникает необходимость введения поправок, что также увеличивает объём вычислений. Погрешности же вычислений в таких случаях в частности могут приводить ошибочному решению (ложная сходимость) [36].

Учитывая, что мириться с несоблюдением закона сохранения вещества можно лишь при описании динамики кратковременных процессов в возбудимых клетках [30, 37, 38], предпочтительным является метод прямого математического учёта разрыва параметров, на основе соответствующих уравнений непрерывности [36]. Это подход позволяет не только отказаться от приближённого описания пространственной зависимости параметров многослойных систем, но и даёт дополнительные преимущества в виде компактности и быстродействия вычислительной схемы.

Таким образом, теоретическое описание динамики пространственного распределения ионов и потенциалов остаётся лишь частично решённой задачей. Существует определённый пробел в анализе динамики распределения концентраций ионов и самосогласованного электрического потенциала в многослойных системах в условиях необратимых и долгопериодических изменений параметров. К таким системам относятся, например, совокупности возбудимых клеток, мембраны которых могут на длительное время менять свою проницаемость для различных ионов. Существующие экспериментальные данные, полученные на таких объектах, ожидают соответствующего анализа [39–43].

Отдельно следует отметить ограниченность традиционных моделей в части описания динамики примембранной концентрации ионов в условиях быстрых колебаний мембранного потенциала (потенциалы действия). Базовые модели фактически не распространяются на примембранный слой, несмотря на давность постановки вопроса [44, 45], а детальные модели вынуждены выбирать приближённые законы изменения параметров вблизи мембраны и применять ресурсоёмкие вычислительные схемы, либо игнорировать неконсервативность численной схемы. Учитывая, что неполный учёт особенностей примембранного распределения ионов влечёт неадекватность понимания процессов начальной активации потенциал- и лиганд- зависимых сенсоров, располагающихся на клеточной мембране и в её ближайшей окрестности [1, 46], необходимо дальнейшее развитие моделей возбудимых клеток и тканей.

В данной работе предлагается усовершенствование электродиффузионной модели возбудимой клеточной мембраны в виде частного метода численного решения системы уравнений НПП, обладающего свойством консервативности. Рассматриваемый метод позволяет вычислять динамику концентраций ионов и электрических потенциалов для широкого диапазона условий: равновесные потенциалы, быстропеременные, долгопериодические и необратимые изменения в условиях ограниченного внешнего объёма и т.п. При этом строится компактная численная схема в предположении о разрыве параметров системы (коэффициенты диффузии, диэлектрические проницаемости) на границах раздела фаз многослойной среды.

# МЕТОДЫ

## Постановка задачи и численная схема

Основная техническая задача заключается в численном решении системы уравнений Нерста-Планка-Пуассона для одномерного пространства, разделённого на три части (домена), соответствующие внутриклеточной среде, мембране и внеклеточному пространству (рис. 1). В прямоугольной системе координат уравнения принимают вид

$$\frac{\partial c_i}{\partial t} = D_i^d \left( \frac{\partial^2 c_i}{\partial x^2} + \frac{z_i F}{RT} \frac{\partial (c_i \, \partial \varphi / \partial x)}{\partial x} \right) \tag{1}$$

$$\frac{\partial^2 \varphi}{\partial x^2} = \frac{-F}{\varepsilon_d \varepsilon 0} \sum_{i=1}^{k} z_i c_i \tag{2}$$

где $c_i$, $z_i$ – соответственно, концентрация и зарядовое число иона $i$-го сорта, $D_i^d$ – коэффициент диффузии иона сорта $i$ в одном из пространственных доменов ($d$), $\varphi$ – электрический потенциал, $\varepsilon_d$ – диэлектрическая проницаемость среды в домене $d$, $\varepsilon 0$ – диэлектрическая проницаемость вакуума, $k$ – количество ионов в исследуемой среде, $F$ – постоянная Фарадея, $R$ – газовая постоянная, $T$ – абсолютная температура (принята равной 300 К).

Для решения уравнений (1-2) численным методом разобьём пространственный интервал на $N$ элементов с постоянным шагом $dx$. При этом координаты узлов сетки будут соответствовать расстоянию от центра моделируемой клетки. Решение системы уравнений будем искать относительно величины $\partial \varphi / \partial x$, введя замену $E = \partial \varphi / \partial x$. Используя чисто неявную схему, получим следующую дискретную форму для внутренних узлов:

$$\frac{c_{i,p}^{n+1} - c_{i,p}^{n}}{dt} \frac{1}{D_{i,p}} = \frac{c_{i,p+1}^{n+1} - 2c_{i,p}^{n+1} + c_{i,p-1}^{n+1}}{dx^2} + \frac{z_i F}{RT} \frac{(c_{i,p+1}^{n+1} E_{p+1}^{n+1} - c_{i,p-1}^{n+1} E_{p-1}^{n+1})}{2dx} \tag{3}$$

$$\frac{E_{p+1}^{n+1} - E_{p-1}^{n+1}}{2dx} = \frac{-F}{\varepsilon_p \varepsilon 0} \sum_{i=1}^{k} z_i c_{i,p}^{n+1} \tag{4}$$

где $c_{i,p}^{n}$ – концентрация иона сорта $i$ в узле сетки с номером $p$ и в момент времени с номером $n$, $D_{i,p}$ – коэффициент диффузии иона сорта $i$ в узле сетки с номером $p$, $\varepsilon_p$ – диэлектрическая проницаемость в узле сетки с номером $p$, $dt$ – шаг дискретизации по времени. В данном исследовании полагается разрывная зависимость для коэффициентов диффузии и диэлектрической проницаемости (рис. 1):

$$D_{i,p} = \begin{cases} D_i^{Int}, & p \leq m1 \\ D_i^{M}, & m1 < p \leq m2 \\ D_i^{Ext}, & p > m2 \end{cases} \tag{5}$$

$$\varepsilon_p = \begin{cases} \varepsilon^{Int}, & p \leq m1 \\ \varepsilon^{M}, & m1 < p \leq m2 \\ \varepsilon^{Ext}, & p > m2 \end{cases} \tag{6}$$

где $D_i^{Int}$, $D_i^{M}$, $D_i^{Ext}$ – коэффициенты диффузии иона сорта $i$, соответственно, во внутриклеточном, мембранном и внеклеточном доменах; $\varepsilon^{Int}$, $\varepsilon^{M}$, $\varepsilon^{Ext}$ – коэффициенты диэлектрической проницаемости, соответственно, во внутриклеточном, мембранном и внеклеточном доменах; $m1$ и $m2$ – номера граничных узлов (рис. 1, $m$ – последний номер узла сетки перед границей между доменами, $m+1$ – первый номер узла соседнего домена).

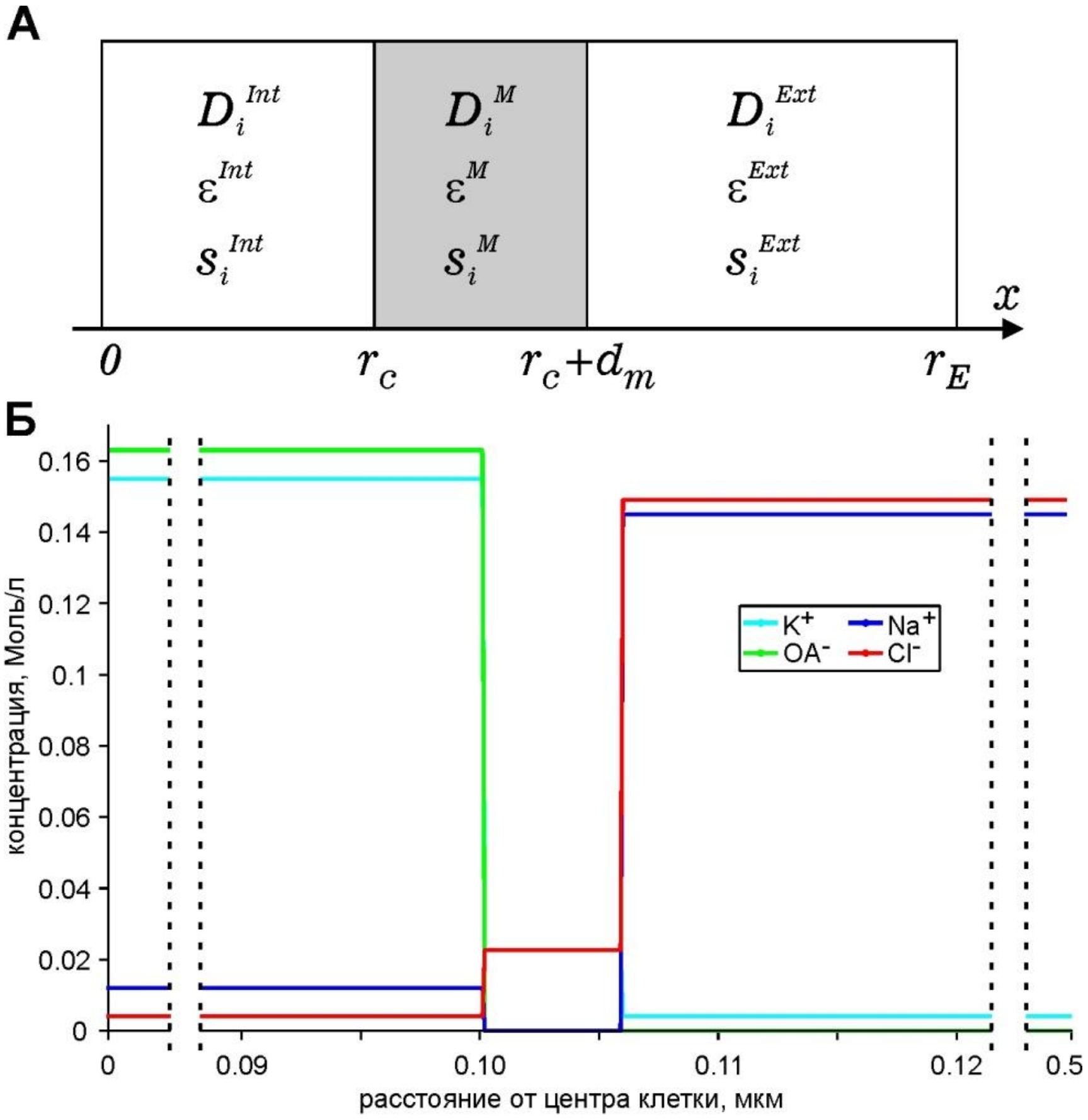

**Рис. 1.** Схема моделируемого пространства. А) Пространство разделено на три домена, каждый из которых характеризуется собственными коэффициентами диффузии ионов ($D$), диэлектрической проницаемости ($\varepsilon$) и коэффициентами растворимости ионов ($s$). Отрезок от $x = 0$ (центр клетки), до $x = r_c$ (внутренняя поверхность мембраны) соответствует внутриклеточному домену (индекс *Int*). Отрезок $r_c < x \leq (r_c+d_m)$ – мембранный домен (индекс *M*); $d_m$ – толщина мембраны. Отрезок от $x = r_c+d_m$ (внешняя стороны мембраны) до $x = r_E$ (граница моделируемого пространства) – внеклеточный домен (индекс *Ext*). Выбраны следующие размеры: $r_c = 100$ нм, $d_m = 6$ нм, $r_E = 500$ нм. Б) Начальное распределение ионов калия ($K^+$), натрия ($Na^+$), хлора ($Cl^-$) и органических анионов ($OA^-$). Точные значения начальных концентраций приведены в таблице 2

## Граничные условия

Частный случай учёта разрыва параметров в многослойное среде приводит к условию равенства потоков вещества на каждой промежуточной границе (граничные условия четвёртого рода)

$$D_{IN}\left(\frac{\partial c_{IN}}{\partial x}+\frac{zF}{RT}c_{IN}\frac{\partial \varphi_{IN}}{\partial x}\right)=D_{OUT}\left(\frac{\partial c_{OUT}}{\partial x}+\frac{zF}{RT}c_{OUT}\frac{\partial \varphi_{OUT}}{\partial x}\right) \tag{7}$$

где индекс *IN* соответствует величинам слева от границы, а *OUT* – справа. Предварительный анализ показал, что традиционные схемы дискретизации уравнения (7) оказываются неконсервативными. Поэтому условия сопряжения потоков на внутренних (межфазных) границах и уравнения для внешних границ области решения выведем из уравнения баланса [37]. Вычислим общее количество иона сорта $i$, проинтегрировав концентрацию по всему объёму:

$$V_i^n=\left(c_{i,1}^n+c_{i,N}^n\right)\frac{dx}{2}+\sum_{p=2}^{N-1}c_{i,p}^n dx \tag{8}$$

где $V_i^n$ – суммарное количество частиц $i$-го сорта в момент времени $n$. Далее запишем производную по времени обеих частей уравнения (8), заменяя производную по времени от концентрации в правой части на правую часть уравнения (3):

$$\begin{gathered}
\frac{V_i^{n+1}-V_i^n}{dt}=\sum_{i=2}^{N-1}D_{i,p}\left[\frac{c_{i,p+1}^{n+1}-2c_{i,p}^{n+1}+c_{i,p-1}^{n+1}}{dx}+\frac{z_iF}{RT}\frac{(c_{i,p+1}^{n+1}E_{p+1}^{n+1}-c_{i,p-1}^{n+1}E_{p-1}^{n+1})}{2}\right] \\
+(\frac{c_{i,1}^{n+1}-c_{i,1}^n}{dt}+\frac{c_{i,N}^{n+1}-c_{i,N}^n}{dt})\frac{dx}{2}
\end{gathered} \tag{9}$$

Используя телескопический эффект [37], получаем в остатке только слагаемые, соответствующие приграничным узлам. Выполнение закона сохранения вещества обеспечивается обнулением левой части уравнения (9). При этом, полагая независимое равенство нулю сумм членов, относящихся к каждой внутренней и внешней границе системы, приходим к ряду граничных уравнений. Для границы между внутриклеточной средой и мембраной (при $p = m1+1$) получим

$$\begin{gathered}
\left(c_{i,p}^{n+1}-c_{i,p}^n\right)\frac{dx}{dt}+\left(c_{i,p-1}^{n+1}-c_{i,p-1}^n\right)\frac{dx}{dt}= \\
-D_i^{Int}\left(\frac{c_{i,p-1}^{n+1}-c_{i,p-2}^{n-1}}{dx}+\frac{z_iF}{RT}\left(c_{i,p-1}^{n+1}E_{p-1}^{n+1}+c_{i,p-2}^{n+1}E_{p-2}^{n+1}\right)\right) \\
-D_i^{M}\left(\frac{c_{i,p}^{n+1}-c_{i,p+1}^{n-1}}{dx}-\frac{z_iF}{RT}(c_{i,p}^{n+1}E_p^{n+1}+c_{i,p+1}^{n+1}E_{p+1}^{n+1})\right)
\end{gathered} \tag{10.1}$$

Аналогично для границы между мембраной и внеклеточной средой (при $p = m2+1$) получим

$$
\begin{gathered}
\left(c_{i,p}^{n+1} - c_{i,p}^{n}\right)\frac{dx}{dt} + \left(c_{i,p-1}^{n+1} - c_{i,p-1}^{n}\right)\frac{dx}{dt} = \\
-D_i^{M}\left(\frac{c_{i,p-1}^{n+1} - c_{i,p-2}^{n-1}}{dx} + \frac{z_i F}{RT}\left(c_{i,p-1}^{n+1}E_{p-1}^{n+1} + c_{i,p-2}^{n+1}E_{p-2}^{n+1}\right)\right) \\
-D_i^{Ext}\left(\frac{c_{i,p}^{n+1} - c_{i,p+1}^{n-1}}{dx} - \frac{z_i F}{RT}(c_{i,p}^{n+1}E_{p}^{n+1} + c_{i,p+1}^{n+1}E_{p+1}^{n+1})\right)
\end{gathered}
\tag{10.2}
$$

Для левой внешней границы ($p = 1$):

$$
\left(c_{i,p}^{n+1} - c_{i,p}^{n}\right)\frac{dx}{2dt} = -D_i^{Int}\left(\frac{c_{i,p}^{n+1} - c_{i,p+1}^{n-1}}{dx} - \frac{z_i F}{RT}(c_{i,p}^{n+1}E_{p}^{n+1} + c_{i,p+1}^{n+1}E_{p+1}^{n+1})\right)
\tag{11}
$$

Для правой внешней границы ($p = N$):

$$
\left(c_{i,p}^{n+1} - c_{i,p}^{n}\right)\frac{dx}{2dt} = -D_i^{Ext}\left(\frac{c_{i,p}^{n+1} - c_{i,p-1}^{n-1}}{dx} + \frac{z_i F}{RT}\left(c_{i,p}^{n+1}E_{p}^{n+1} + c_{i,p-1}^{n+1}E_{p-1}^{n+1}\right)\right)
\tag{12}
$$

Уравнения (11) и (12) в данном случае являются заменой традиционного условия Неймана для внешних границ системы.

При этом принимается равенство концентраций в смежных узлах сетки на внутренних границах (условие непрерывности) [47]

$$
s_i^{Int} c_{i,m1}^{n+1} = s_i^{M} c_{i,m1+1}^{n+1}
\tag{13.1}
$$

$$
s_i^{M} c_{i,m2}^{n+1} = s_i^{Ext} c_{i,m2+1}^{n+1}
\tag{13.2}
$$

где $s_i^{Int}$, $s_i^{M}$, $s_i^{Ext}$ – коэффициенты растворимостей иона сорта $i$, соответственно, во внутриклеточном, мембранном и внеклеточном доменах.

Граничное условие для градиента электрического потенциала на левой ($p = 1$) и правой ($p = N$) внешних границах выбрано в виде условия электрической изоляции [48]

$$
E_p^{n+1} = 0
\tag{14}
$$

На внутренних границах считаем, что, с одной стороны, (при $p = m1$ и $p = m2$) выполняется уравнение Пуассона:

$$
\frac{E_p^{n+1} - E_{p-1}^{n+1}}{dx} = \frac{-F}{\varepsilon_p \varepsilon 0}\sum_{i=1}^{k} z_i c_{i,p}^{n+1}
\tag{15}
$$

а с другой, имеет место скачок поля на границе сред с нулевым поверхностным зарядом [49]

$$
\varepsilon^{Int} E_{p-1}^{n+1} = \varepsilon^{M} E_p^{n+1}, p = m1 + 1
\tag{16.1}
$$

$$
\varepsilon^{M} E_{p-1}^{n+1} = \varepsilon^{Ext} E_p^{n+1}, p = m2 + 1
\tag{16.2}
$$

При решении системы алгебраических уравнений, возникающих вследствие дискретизации, используется линеаризация вида

$$c_{i,p}^{n+1}E_p^{n+1} = \frac{c_{i,p}^{n+1}E_p^{n} + c_{i,p}^{n}E_p^{n+1}}{2} \tag{17}$$

включающая усреднение линейных членов

$$\frac{c_{i,p}^{n+1} - 2c_{i,p}^{n+1} + c_{i,p}^{n+1}}{dx^2} = \frac{c_{i,p}^{n+1} - 2c_{i,p}^{n+1} + c_{i,p}^{n+1} + c_{i,p}^{n} - 2c_{i,p}^{n} + c_{i,p}^{n}}{2dx^2} \tag{18}$$

$$\frac{E_{p+1}^{n+1} - E_{p-1}^{n+1}}{2dx} = \frac{E_{p+1}^{n+1} - E_{p-1}^{n+1} + E_{p+1}^{n} - E_{p-1}^{n}}{4dx} \tag{19}$$

и обеспечивающая симметричность схемы по времени [48].

## Параметры моделируемой среды

Значения основных параметров моделируемой среды отображены в таблице 1. Важно отметить, что в данном исследовании полагалось наличие внутриклеточных анионов органической природы ($OA^-$), для которых мембрана клетки непроницаема. Коэффициенты диффузии ионов в мембране клетки следует рассматривать как оценку их подвижности при усреднении по всей мембране. Два значения коэффициента диффузии натрия в мембранном домене соответствуют двум исследуемым состояниям моделируемой системы.

**Таблица 1.** Значения основных параметров модели

| параметр \ домен | внутри-клеточный | мембранный | вне-клеточный |
| --- | --- | --- | --- |
| коэффициент диффузии калия ($D_K$, $\times 10^9 м^2/с$) | 1.7 | 1.0 | 1.7 |
| коэффициент диффузии органических анионов ($D_{OA}$, $\times 10^9 м^2/с$) | 0.1 | 0 | 0 |
| коэффициент диффузии натрия ($D_{Na}$, $\times 10^9 м^2/с$) | 1.2 | 0 / 0.05 | 1.2 |
| коэффициент диффузии хлора ($D_{Cl}$, $\times 10^9 м^2/с$) | 1.7 | 1.0 | 1.7 |
| коэффициент растворимости калия ($s_K$, $\times 10^9 м^2/с$) | 1 | 1 | 1 |
| коэффициент растворимости органических анионов ($s_{OA}$, $\times 10^9 м^2/с$) | 1 | 1 | 1 |
| коэффициент растворимости натрия ($s_{Na}$, $\times 10^9 м^2/с$) | 1 | 1 | 1 |
| коэффициент диффузии хлора ($s_{Cl}$, $\times 10^9 м^2/с$) | 1 | 1 | 1 |
| коэффициент диэлектрической проницаемости ($\varepsilon$) | 80 | 2.5 | 80 |

Начальные значения концентраций ионов в средах отображены в таблице 2. Значения выбраны в соответствии с общепринятым представлением о составах внеклеточной и внутриклеточной сред [35, 50]. Отличие заключается в выбранном способе достижения суммарной электронейтральности сред. Чаще всего компенсирующим внутриклеточным анионом является хлор. В данном же случае необходимое количество отрицательного заряда добирается за счёт органических анионов. Концентрации калия и хлора в мембранном домене произвольно выбраны на уровне ожидаемого по предварительным оценкам равновесного значения (22.66 мМоль/л).

**Таблица 2.** Начальное распределение концентраций ионов

| параметр \ домен | внутри-клеточный | мембранный | вне-клеточный |
|---|---|---|---|
| концентрация калия ($[K^+]$, мМоль/л) | 155 | 22.66 | 4 |
| концентрация органических анионов ($[OA^-]$, мМоль/л) | 163 | 0 | 0 |
| концентрация натрия ($[Na^+]$, мМоль/л) | 12 | 0 | 145 |
| концентрация хлора ($[Cl^-]$, мМоль/л) | 4 | 22.66 | 149 |

### Оценка погрешностей

В качестве меры точности численной схемы выбрана величина относительного отклонения суммарного количества каждого иона, вычисляемого по формуле (8):

$$er_i^n = \frac{V_i^n - V0_i}{V0_i} 100\% \tag{20}$$

где $er_i^n$ – ошибка суммарного количества ионов сорта $i$ в момент времени $n$, $V0_i$ – исходное количество ионов сорта $i$.

Все вычисления проделаны для $dx = 0.1$ нм. Стартовый шаг дискретизации по времени ($dt$) составлял 0.01 нс. Для периодов медленных изменений величин $dt$ увеличивался до 3.2 нс. Решение системы линейных алгебраических уравнений производилось в системе MATLAB.

## РЕЗУЛЬТАТЫ И ОБСУЖДЕНИЕ

### Равновесие в состоянии покоя

На первом этапе была проверена способность построенной модели воспроизводить распределения концентраций и электрического потенциала, характерные для состояния покоя возбудимой клетки. В соответствии с этим были выбраны ненулевые проницаемости мембраны для калия и хлора, а проницаемость для натрия принята равной нулю (табл. 1). В модели отсутствует активный перенос Na-K-обменниками, поэтому суммарный натриевый ток в этих условиях равен нулю. В установившемся равновесии средние концентрации ионов во внеклеточной и внутриклеточной средах незначительно отличаются от начальных, что объясняется выбранными условиями замкнутости объёма системы и небольшим перераспределением ионов на границах между доменами (рис. 2А,Б). Значение трансмембранной разности потенциалов установилось на уровне -107 мВ (рис. 2В). Полученные результаты согласуются с представлениями о распределении ионов и электрического потенциала вблизи полупроницаемой мембраны [51–53]. В частности, разность потенциалов близка к уровню потенциала покоя для нейронов и мышечных клеток. Кроме того, связь концентрации ионов в примембранной области и величины электрического потенциала может быть аппроксимировано уравнением Больцмана, а экспоненциальная зависимость электрического потенциала от расстояния до границы сред согласуется с уравнение Пуассона-Больцмана (в приближении Дебая) с поправками на небинарность электролита и ограничение объёма системы.

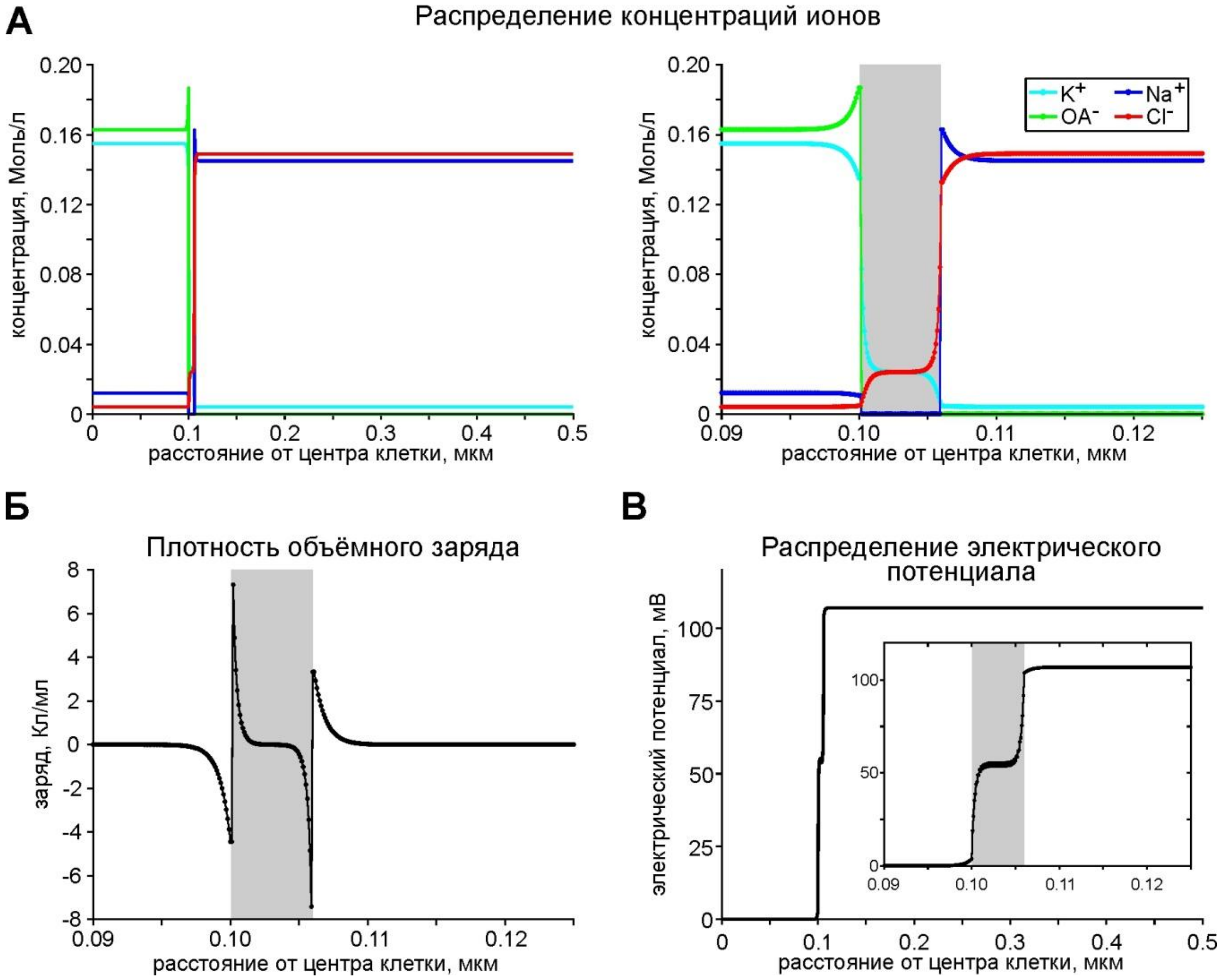

**Рис. 2.** Равновесное распределение ионов и электрического потенциала при нулевой проницаемости мембраны для натрия. А) Распределение концентраций и потенциала через 1.1871 мс после старта модельного времени. Справа показан увеличенный участок вблизи мембраны с характерным разделением разнозаряженных ионов на границах между доменами. Мембранный домен обозначен серым прямоугольником. Б) График распределения объёмного заряда в примембранной области Плотность заряда на удалении от границы сред стремится к нулю. В) Распределение электрического потенциала. На вставке показан увеличенный примембранный участок, в котором происходит основной скачок разности потенциалов

## Равновесие в состоянии деполяризацонного блока

Далее исследована динамика распределений в условиях ненулевой проницаемости мембраны для натрия, которая мгновенно повышается до уровня 0.05. Эта часть численного эксперимента воспроизводит необратимую деполяризацию возбудимой клетки, при которой не происходит последующее уменьшение проницаемости мембраны для натрия и восстановление ионных градиентов с помощью активного транспорта. Такое поведение (деполяризацонный блок) характерно, например, для нейронов в условиях распространяющихся деполяризаций [54–57]. Вычисления показывают сложную динамику концентраций ионов и потенциалов на границах раздела фаз в первые десятки микросекунд после мгновенного увеличения проницаемости мембраны для ионов натрия (рис. 3). В частности пространственное распределение натрия характеризуется значительной неравномерностью в течение до 30 мкс (рис. 3А). В этот период концентрация иона вблизи мембраны кратно превышает таковую в остальном объёме клетки. Подобный численный эксперимент позволяет оценить эффективную концентрацию ключевых сигнальных ионов при анализе механизмов клеточной сигнализации, в которых участвуют мембранные сенсоры.

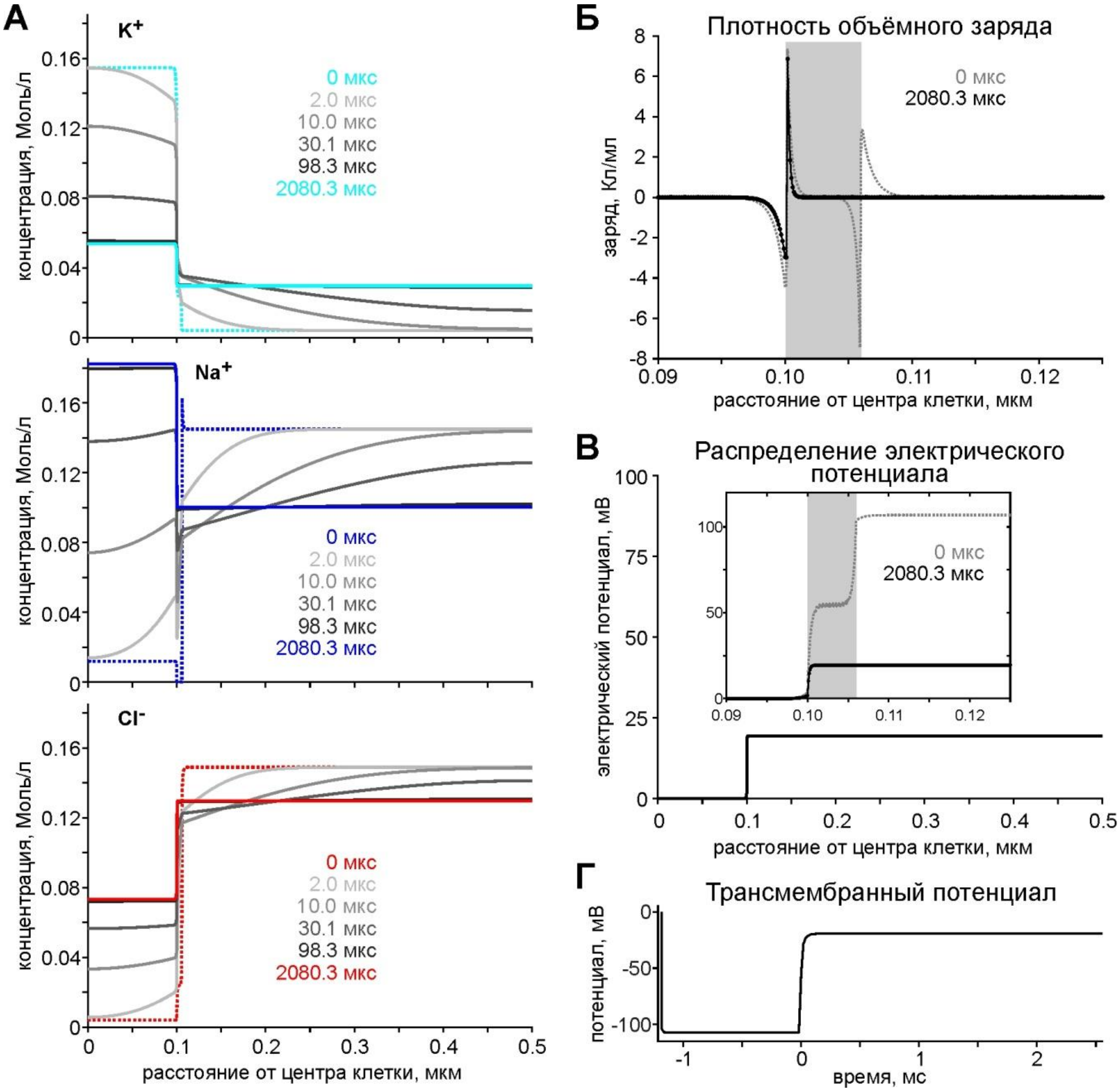

**Рис. 3.** Эволюция распределений ионов и электрического потенциала при необратимом изменении проницаемости мембраны для натрия. А) Распределение концентраций калия, натрия и хлора, соответственно, через 2, 10, 30.1, 98.3 и 2080.3 мкс после повышения проницаемости мембраны для натрия. Новое равновесное состояние практически достигается через 0.25 мс после начала диффузии ионов натрия. Б) Сравнение равновесных распределений зарядов до (0мс) и после (2.0803мс) повышения проницаемости мембраны для натрия. В) Новое распределение электрического потенциала. На вставке показан примембранный участок. Г) Изменение трансмембранной разности потенциалов при переходах между равновесными состояниями. Ноль на шкале времени соответствует моменту повышения проницаемости мембраны для натрия

## Консервативность численной схемы

Основная цель данной работы заключается в поиске подходящей численной схемы, обеспечивающей выполнение закона сохранения массы при решении системы уравнений НПП с разрывными параметрами. На рисунке 4 показаны графики относительной ошибки вычислений, оценённой по формуле (20), и первая производная от неё по времени. Также показана зависимость суммарного заряда системы от времени и скорость его изменения. Приведённые графики указывают на ограниченность погрешностей как для отдельных ионов, так и для суммарного заряда системы. Другими словами, со временем ошибка перестаёт меняться и остаётся в пределах, которые тем уже, чем меньше выбранный шаг дискретизации.

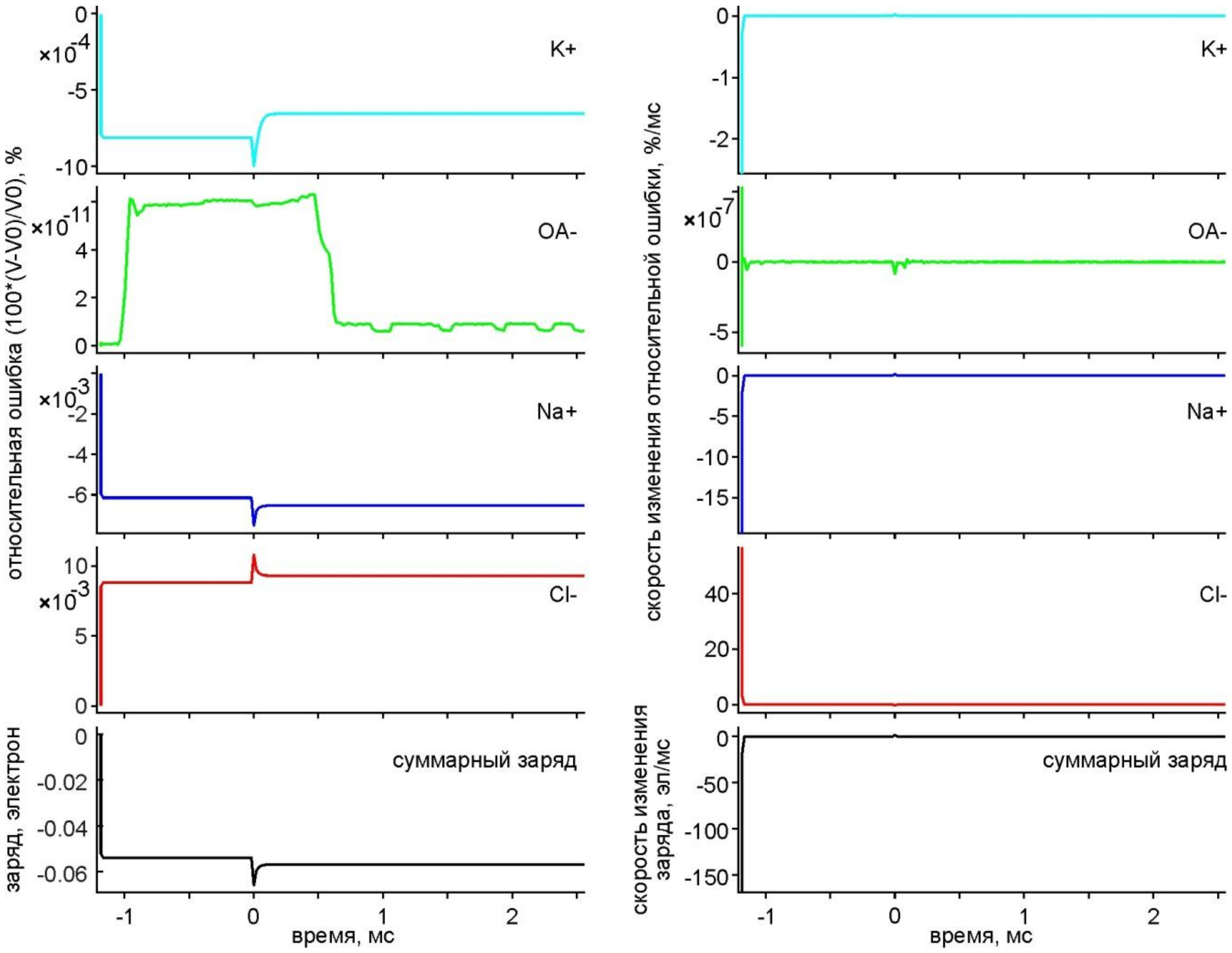

**Рис. 4.** Ограниченность ошибки вычислений. Слева показаны относительные ошибки (оценка по формуле (20)) и суммарный заряд системы. Ноль на шкале времени соответствует моменту повышения проницаемости мембраны для натрия. Относительная ошибка остаётся ограниченной, а суммарный заряд изначально электронейтральной системы не превышает заряда одного электрона в течение всего времени моделирования. Справа приведены графики скоростей изменения относительных ошибок и суммарного заряда системы. Стремление скоростей к нулю при достижении равновесных состояний также указывает на ограниченность погрешностей вычислений

## ЗАКЛЮЧЕНИЕ

Разработанная вычислительная схема для решения системы уравнений НПП проявляет свойства устойчивости и сходимости, обеспечивая выполнение закона сохранения массы. Применённый при этом балансный метод для уравнений с разрывными коэффициентами позволяет обойтись без сгущения узлов пространственной сетки и сохранить высокую скорость вычислений. Несмотря на то, что выбранные параметры модели не полностью соответствуют реальным системам, они позволяют проверить принципиальную работоспособность вычислительной схемы и её пригодность для описания электродиффузии в системе с внутренними границами.

Созданная модель мембраны возбудимой клетки также позволяет детально изучать эффекты подвижности органических анионов, которые обычно полагаются зафиксированными и равномерно распределёнными в объёме клетки. В классической литературе встречаются указания на наличие во внутриклеточной среде фиксированных зарядов [8, 51], но в большинстве модельных работ их место занимает хлор [35, 50, 58]. Учитывая возможную роль органических анионов в процессах длительного характера [10, 37], желательно строить модели, включающие не только их наличие, но и возможную подвижность.

Построенная в данной работе модель с одной стороны учитывает детали динамики концентраций и электрических потенциалов в примембранной области - ключевой зоне для трансдукции сигналов межклеточной коммуникации [1, 46], а с другой - адекватно описывает влияние ограниченного пространства внеклеточной среды, что может быть существенным дополнением к многомасштабным моделям таких медленных процессов как распространяющиеся деполяризации [21, 59–61]. Совокупность указанных степеней свободы модели открывает новые возможности исследования процессов генерации патологических электрофизиологических сигналов, характерных для эпилепсии, мигрени, ишемии и других расстройств центральной нервной системы.

Работа выполнена при поддержке гранта Российского научного фонда № 22-15-00236-П, https://rscf.ru/project/22-15-00236/.